\documentclass[journal]{IEEEtran}
\usepackage{bm}
\usepackage{amsmath}
\usepackage{amssymb}
\usepackage{amsthm}
\usepackage{graphicx}
\usepackage{amsfonts}
\usepackage{algorithmic}
\usepackage{algorithm}
\usepackage{array}
\usepackage[caption=false,font=footnotesize,labelfont=rm,textfont=rm]{subfig}
\usepackage{textcomp}
\usepackage{stfloats}
\usepackage{url}
\usepackage{placeins}
\usepackage{verbatim}
\usepackage{cite}
\usepackage{mathrsfs}
\usepackage{xcolor}
\usepackage{derivative}
\usepackage{dsfont}
\usepackage{empheq}
\usepackage{circuitikz}
\usepackage{diagbox}
\usepackage{bm}
\usepackage{booktabs}
\usepackage{multirow}
\usepackage{enumitem}
\usepackage{tikz}
 \usepackage{hyperref}

\newtheorem{lemma}{Lemma}
\theoremstyle{definition}

\theoremstyle{remark}

\theoremstyle{plain}
\newtheorem{theorem}{Theorem}

\usepackage{multirow,graphicx}

\newcounter{runningexamplepart}
\renewcommand{\therunningexamplepart}{1.\arabic{runningexamplepart}}
 
\newcounter{mainequationbackup}

\newcounter{standaloneexample}
\newenvironment{example}[1][]{%
  \refstepcounter{standaloneexample}%
  \par\noindent\textbf{Example~\arabic{standaloneexample}%
  \if\relax\detokenize{#1}\relax\else\ (#1)\fi.}\quad\ignorespaces
}{%
  \par\medskip
}

\usepackage{bm}
\usepackage{amssymb}
\newcommand{\Jl}{\bm{\mathsf{J}}_{\mathcal{LL}}}

\newcommand{\R}{\mathbb{R}}
\newcommand{\C}{\mathbb{C}}

\newcommand{\EE}{\mathcal{E}}
\newcommand{\dg}{\operatorname{dg}}
\newcommand{\blkdg}{\operatorname{blkdg}}

\newcommand{\bJ}{\bm{J}}

\newcommand{\ee}{\bm{e}}
\newcommand{\me}{\bm{m}_{e}}

\newcommand{\Vmag}[1]{\lvert V_{#1}\rvert}
\newcommand{\Vmagb}[1]{\lvert \overline{V}_{#1}\rvert}
\newcommand{\bVmag}{\lvert\bm{V}\rvert}

\newcommand{\bvmag}{\lvert\bm{v}\rvert}
\newcommand{\vmag}[1]{\lvert v_{#1}\rvert}
\newcommand{\bSig}{\bm{\Sigma}}

\newcommand{\one}{\mathbf{1}}

\newcommand{\zero}{\mathbf{0}}
\newcommand \bomega{\boldsymbol{\omega}}

\newcommand \sfH{\mathsf{H}}

\newcommand{\Imat}{\mathbb{I}}
\newcommand{\Jmat}{\mathbb{J}}

\newcommand{\blkdiag}{\mathrm{blkdg}}
\newcommand{\diag}{\mathrm{dg}}

\newcommand{\vect}{\mathrm{vec}}

\begin{document}

\title{Voltage-phasor Divider}

\author{
  \IEEEauthorblockN{
   Bijit Kumar Dey, Damola Ajeyemi, Emiliano Dall'Anese, and Sairaj Dhople
  }
  \thanks{The work of B. K. Dey and S. V. Dhople was supported in part by the U.S. Department of Energy's (DOE's) Office of Critical Minerals and Energy innovation under the Integrated Energy Systems Office via Award Number 38637 (UNIFI Consortium). The work of D. Ajeyemi and E. Dall'Anese was supported in part by the U.S. DOE's Office of Electricity, Advanced Grid Modeling program. The views expressed herein do not necessarily represent the views of the U.S. DOE or the United States Government. B. K. Dey and S. V. Dhople are with the Department of Electrical and Computer Engineering at the University of Minnesota, Minneapolis, MN, USA (e-mails: dey00032, sdhople@umn.edu). D. Ajeyemi and E. Dall'Anese are with the Division of Systems Engineering, Boston University, Boston, MA, USA (e-mails: dajeyemi, edallane@bu.edu).}
}

\maketitle

\begin{abstract}
This paper extends the concept of the voltage-divider rule to AC power networks with $RL$ lines interconnecting nodes that feature active- and reactive-power injection/withdrawal constraints. The proposed voltage\textit{-phasor} divider establishes a linear time invariant relationship between voltage-phasor magnitudes and phases across nodes in the network around an operating point. The most general version of the voltage-phasor divider preserves the impact of line dynamics, accommodates heterogeneity of $r/x$ ratios of the lines, and admits arbitrary steady-state loading conditions. An approximate-but-realizable form, synthesized via systematic frequency-domain design, addresses settings where stability and causality cannot be ascertained or presupposed in the general version. 
\end{abstract}

\begin{IEEEkeywords}
Electromagnetic transient, power flow, transfer-function matrices, voltage divider.
\end{IEEEkeywords}

\section{Introduction}\label{sec:intro}
\IEEEPARstart{T}{he} \textit{voltage-divider} rule is conventionally understood as the relationship between voltages of complementary sets of nodes in a linear electrical network. The relationship is linear, and the coefficients appear as rational functions of interconnecting impedances.\footnote{Circuits deliberately engineered to realize a desired relationship between an input and output voltage are also referred to, in a polysemous manner,  as voltage dividers. These are plainly not our focus.} Guided by the aspiration to develop a version that is applicable to the constitution and operation of power grids, this paper examines AC electrical networks with $RL$ transmission lines interconnecting nodes with active- and reactive-power injection/withdrawal constraints. The nonlinearities introduced by power constraints imply that a closed-form counterpart to the voltage-divider rule, as we conventionally understand it, cannot be obtained. As an alternative, we develop a small-signal version that takes the form of a linear time invariant~(LTI) relationship between nodal-voltage phases and magnitudes (with, as we will see, power injections featuring alongside). We term this the \textit{voltage-phasor divider}~(VPD) to underscore the link to power networks.  

\subsubsection*{Formulation}
\begin{figure}[!t]
  \centering
    \subfloat[]{\includegraphics[width=0.610\columnwidth]{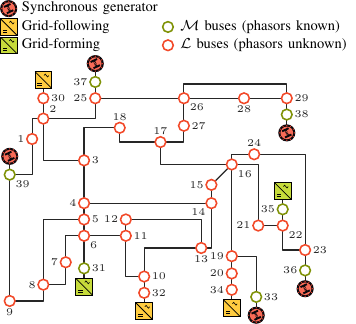}%
    \label{fig:dspf_voltage_phasor_reconstruction}}\hfill
  \subfloat[]{\includegraphics[width=0.373\columnwidth]{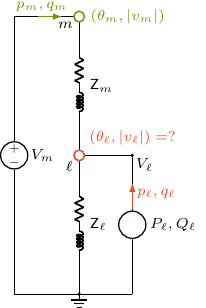}%
    \label{fig:divider}}
  \caption{(a)~Modified IEEE $39$-bus network examined in case studies with heterogeneous resources and nodes partitioned into subsets $\mathcal{M}$ (phasors known) and $\mathcal{L}$ (phasors unknown). (b)~Canonical circuit examined in running example that, without power injections, presents the proverbial relationship~\eqref{eq:voltage_divider_example}.}
  \label{fig:vpd_namesake}
\end{figure}

Suppose we are interested in estimating the relationship between voltage phasors at buses where they are unknown, collected in subset $\mathcal L$, and known voltage phasors at buses collected in subset $\mathcal{M}$. (See Fig.~\ref{fig:dspf_voltage_phasor_reconstruction}.) Denote small-signal perturbations in phases and magnitudes (around an operating point) by $\bm \theta_{\mathcal 
L}(s), \vert \bm{v}_\mathcal{L}\vert(s)$, $\bm \theta_\mathcal{M}(s), \vert\bm v_{\mathcal M}\vert(s)$. The desired relationship assumes the form: 
\begin{equation}\label{eq:ideal_vpd_primer}
  \begin{bmatrix}
   \bm \theta_{\mathcal L}(s)\\ \vert \bm{v}_\mathcal{L}\vert(s)  
 \end{bmatrix}
 = \bm{\bm{\mathsf{J}}}_{\nu \rho}(s) \begin{bmatrix}
     \bm p_{\mathcal L}(s)\\\bm q_\mathcal{L}(s)
 \end{bmatrix} + \bm{\bm{\mathsf{J}}}_{\nu \nu}(s)\begin{bmatrix}
      \bm \theta_\mathcal{M}(s)\\\vert\bm v_{\mathcal M}\vert(s)
   \end{bmatrix},
\end{equation}
where $\bm p_{\mathcal L}(s),\bm q_\mathcal{L}(s)$ are power injections and withdrawals at $\mathcal L$ buses. We concern ourselves with uncovering transfer-function matrices $\bm{\mathsf{J}}_{\nu \rho}(s), \bm{\mathsf{J}}_{\nu \nu}(s)$ in analytical closed form as functions of topology and constitution of the network, establishing conditions under which they exist, and examining whether they correspond to realizable (i.e., stable and causal) LTI systems. Notably, our derivation proceeds without resorting to analytical convenience afforded by typical assumptions in power-systems analysis (e.g., timescale separation, decoupling of active/reactive power and voltage magnitude/angle, small-angle differences, uniform voltage magnitudes, and uniform $r/x$ ratios or lossless transmission lines). 
 
The formulation is deliberately engineered to line up with the constitution of contemporary grids featuring diverse resources that synthesize voltages autonomously via internal controls (e.g., synchronous generators and grid-forming inverters) and those that follow the terminal voltages as an input (e.g., grid-following inverters, standard load models, zero-injection junctions). Aligning these resource types with the VPD formulation in~\eqref{eq:ideal_vpd_primer}, we see $\mathcal{L}$ nodes are likely to contain the latter type of resources while $\mathcal{M}$ nodes are likely to contain the former. Figure~\ref{fig:dspf_voltage_phasor_reconstruction} illustrates this for a modified IEEE 39-bus system that is utilized in the case studies.  

\subsubsection*{Approach}
Towards developing~\eqref{eq:ideal_vpd_primer}, we begin with the nonlinear differential algebraic equation model that governs line currents and active- and reactive-power nodal injections/withdrawals. Linearizing this model yields an LTI, multi-input-multi-output (MIMO) transfer-function matrix that maps small-signal deviations in voltage-phasor angle and magnitude (inputs) to small-signal deviations in active- and reactive-power injections/withdrawals (outputs); we term this the \textit{network-dynamics transfer-function matrix}. Algebraic manipulations of this matrix yield~\eqref{eq:ideal_vpd_primer} with $\bm{\mathsf{J}}_{\nu\rho}(s)$ and $\bm{\mathsf{J}}_{\nu\nu}(s)$ composed of its pertinent sub-blocks (and inverses thereof). A central challenge that we address is establishing when $\bm{\mathsf{J}}_{\nu\rho}(s)$ and $\bm{\mathsf{J}}_{\nu\nu}(s)$ are realizable. While the network-dynamics transfer-function matrix is, in itself, realizable (by problem formulation), since inverses of its sub-blocks feature in $\bm{\mathsf{J}}_{\nu\rho}(s)$ and $\bm{\mathsf{J}}_{\nu\nu}(s)$, no guarantees, in terms of causality and stability, are ascertainable in the most general setting. To enable practical applications and circumvent such challenges, we engineer and validate an \textit{approximate-but-realizable} VPD expression. We close out the analytical treatment by examining several variations involving dynamic regimes, network types, and loading conditions with an eye towards balancing realizability, ease of implementation, and computational complexity in analysis and simulations~\cite{Lara-2024}.

\subsubsection*{Related Work}
Three lines of work are directly related to our effort: the first is the frequency divider formula~\cite{milano2016frequency}, the second relates to linearization of power-flow equations~\cite{Mozlan}, and the third is dynamic state estimation (DSE)~\cite{DSE_task_force}. Pertinent connections are reviewed in detail next.

The frequency divider formula was the singular driving inspiration for our investigation. In a nutshell, it allows one to estimate frequencies at a  subset of buses as a function of network susceptance matrices and available frequencies at other buses~\cite{milano2016frequency}. (Another divider-type expression that has been reported in the literature and is tangentially related uncovers contributions of power injections to flows termed \textit{power divider}~\cite{power_dvider}.) While the original frequency-divider formula was tailored to synchronous generator-based grids and did not feature power injections, extensions that feature inverter-based resources~\cite{aghahassani2023extended}, account for fluctuations in power injections~\cite{vaca2026impact}, and rate of change of voltage~\cite{ponce2024complex} have since been developed. Our formulation is more general since it originates from fundamental time-domain circuit dynamics. In fact, we establish precise conditions under which the original frequency-divider formula in~\cite{milano2016frequency} emerges as a special case of VPD. 

Next, we consider the rich body of work associated with linearized power flow models~\cite{Mozlan}. These methods typically invoke the power-flow Jacobian. It turns out that the network-dynamics transfer-function matrix (referenced above) generalizes the power-flow Jacobian and reduces to it in the quasi-static dynamic regime. Building on this, we show how approximate power-flow solutions for $\mathrm{PQ}$-bus voltage magnitudes and phases in distribution networks can be recovered from VPD. 

Finally, interpreting VPD as an estimation algorithm aligns it with DSE. However, typical DSE setups invoke a quasi-static network model, and states associated with load buses are not considered as estimation variables~\cite{DSE_task_force}. Furthermore, estimator tuning requires explicit knowledge of process- and measurement-noise covariances which are recognizably challenging to obtain~\cite{DSE_task_force}. The VPD formulation presents a grounded circuit-theoretic approach to obtain voltage-phasor information and is not centered around a specific algorithm like DSE and other such methodological approaches. 
\subsubsection*{Organization}
The remainder of this manuscript is structured as follows. In Section~\ref{sec:preliminaries}, we present notation along with pertinent concepts of MIMO systems in the frequency domain. In Section~\ref{sec:linearized_network}, we derive the network-dynamics transfer-function matrix, which we use in Section~\ref{sec:VPD} to establish existence, examine realization, and develop variants of VPD. A suite of electromagnetic-transient (EMT) simulation results is offered to evaluate the accuracy of VPD in Section~\ref{sec:cases}. Section~\ref{sec:conclusion} concludes the paper.

Before we begin, we introduce a (running) example featuring the elementary and prototypical topology in Fig.~\ref{fig:vpd_namesake}(b). This is invoked to exemplify key technical developments throughout the remainder of the manuscript. 

\begin{example}\label{ex:namesake_1}
Consider the network in Fig.~\ref{fig:divider} composed of two series-connected impedances, $\mathsf{Z}_m(s), \mathsf{Z}_\ell(s)$, voltage source $V_{m}(s)$, and active/reactive power injections/withdrawals at node $\ell$, $P_\ell(s), Q_\ell(s)$. If $P_\ell(s), Q_\ell(s)$ are ignored, the voltage at the midpoint of the two impedances, $V_\mathrm{\ell}(s)$, is given by the familiar relationship:
\begin{equation}\label{eq:voltage_divider_example}
      V_\ell (s) = \tfrac{\mathsf{Z}_\ell(s)}{\mathsf{Z}_\ell(s) + \mathsf{Z}_m(s)} V_m (s).
\end{equation}
Non-zero $P_\ell(s), Q_\ell(s)$ induce nonlinear constraints, and conventional circuit manipulations that yielded~\eqref{eq:voltage_divider_example} do not reveal a closed-form solution for $V_\ell(s)$. However, given a nominal voltage profile (obtained, e.g., via the numerical solution of involved power-flow equations), VPD uncovers the transfer functions that relate $\theta_\ell, |v_\ell|$ and $\theta_m, |v_m|$ (all understood to be small-signal perturbations around the nominal solution).~\hfill$\blacksquare$
\end{example}

\section{Preliminaries}\label{sec:preliminaries}
This section establishes mathematical notation and summarizes fundamental notions on frequency-domain modeling.

\subsection{Notation}\label{subsec: notation}
The sets of real, integer, and complex numbers are denoted by $\mathbb{R}$, $\mathbb{Z}$, and $\mathbb{C}$, respectively;  $\mathbb{Z}_{\geq0}$ denotes the set of non-negative integers, $\overline{\mathbb C}_+=\{s\in\mathbb C:\operatorname{Re}(s)\geq0\}$ denotes the closed right-half complex plane. Lower- and upper-case boldface symbols, e.g., $\bm y, \bm Y$ denote vectors, matrices. We write $\bm{y}=\vect(y_m)_{m=1}^{N}$ for the vector whose $m$-th entry is $y_m$. Operators $\diag(\cdot)$ and $\blkdiag(\cdot)$ return diagonal and block-diagonal matrices, respectively. Sets are denoted by calligraphic uppercase symbols, e.g., $\mathcal{Y}$. For a matrix $\bm{Y}$, $\bm{Y}^{\top}$, $\bm{Y}^{*}$, $\ker(\bm Y)$, and $\operatorname{rank}(\bm Y)$ denote its transpose, conjugate transpose, null space, and rank, respectively. For Hermitian $\bm Y$, $\bm Y\succ\zero$ indicates the matrix is positive definite. For a square matrix $\bm{Y}$, $\det(\bm{Y})$ denotes its determinant. The identity matrix of dimension $n$ is denoted by $\Imat_n$, similarly, $\zero$ denotes matrix of all zeros, and the all-ones vector of dimension $n$ is denoted $\mathbf{1}_n$. (Dimensions readily discernible from context are not explicitly mentioned.) Standard basis vectors in $\R^2$ are given by $\ee_1=[1~0]^\top$, $\ee_2=[0~1]^\top$, and $\Jmat=[\ee_2~~-\ee_1]$. The Kronecker product is denoted  by $\otimes$. For vectors (or matrices) of identical dimensions, $\odot$ denotes the Hadamard (element-wise) product. The following constructs help contain notation in models: 
\begin{equation*}
\bSig_N=\Imat_N\otimes\bm{1}_2^{\top}, \quad \bm{J}_N=\Imat_N\otimes\Jmat, \quad \bm{J}_E=\Imat_E\otimes\Jmat.
\end{equation*}

Transfer functions are written as sans-serif symbols, e.g., $\mathsf{H}(s)$, and transfer-function matrices as boldface sans-serif symbols, e.g., $\bm{\mathsf{H}}(s)$. The entry in row $m$ and column $n$ of $\bm{\mathsf{H}}(s)$ is denoted $\mathsf{H}_{(m,n)}(s)$. Laplace-domain quantities carry the argument $s$ as needed; the argument is omitted when it is clear from context. The set of $n\times n$ transfer-function matrices whose entries are proper (i.e., numerator degree less than or equal to denominator degree) and rational functions of $s$ is denoted $\mathbb{R}_\mathrm{p}(s)^{n\times n}$;  $\mathcal{RH}_{\infty} \subset \mathbb{R}_\mathrm{p}(s)$ is the set of proper transfer functions or transfer-function matrices with poles lying in the strict left-half complex plane, i.e., $\C\setminus\overline{\C}_+$. 

\subsection{Attributes of Transfer-function Matrices}
\subsubsection{On $\mathbb{R}_\mathrm{p}(s)$, $\mathcal{RH}_{\infty}$~\cite{Goodwin2001_Ch25}}\label{subsec:MIMO_def}
Consider transfer-function matrix $\bm{\sfH}(s) \in \R_\mathrm{p}(s)^{n \times n}$. Its \emph{normal rank} is defined as the highest rank attained for some $s \in \C$. The \emph{transmission zeros} of $\bm{\sfH}(s)$ are defined as those $s \in \C$ (discarding the poles of $\bm{\sfH}(s)$) where the rank of $\bm{\sfH}(s)$ falls below its normal rank, and consequently, $\mathrm{det}(\bm{\sfH}(s))=0$. If all transmission zeros are in $\C\setminus\overline{\C}_+$, $\bm{\sfH}(s)$ is called a \textit{minimum-phase} transfer-function matrix. Furthermore, $\bm{\sfH}(s)\in \R_\mathrm{p}(s)^{n\times n}$ is said to have \textit{full normal rank} if $\exists s\in\C:\operatorname{rank}(\bm{\sfH}(s))=n$.

Next, we discuss conditions so that $\bm{\mathsf{H}}(s)\in \R_\mathrm{p}(s)^{n\times n} \Rightarrow\bm{\mathsf{H}}^{-1}(s)\in \R_\mathrm{p}(s)^{n\times n}$. Assume $\bm{\mathsf{H}}(s)$ to be a transfer-function matrix with all transfer-function entries having the same order. Denote $\zeta$ to be the order of transmission zeros of $\bm{\mathsf{H}}(s)$ at infinity and $\bm{K}_\infty$ to be the high-frequency approximation of $s^\zeta\bm{\mathsf{H}}(s)$. If $\det(\bm{K}_\infty)\neq 0$ holds for $\zeta=0$, then $\bm{\mathsf{H}}(\infty)$ is non-singular and $\bm{\mathsf{H}}^{-1}(s)\in \R^{n\times n}_\mathrm{p}(s)$. Furthermore, $\bm{\mathsf{H}}(s)\in \mathcal{RH}_\infty \Rightarrow \bm{\mathsf{H}}^{-1}(s)\in\mathcal{RH}_\infty$ if:~\cite{Goodwin2001_Ch25}
\begin{itemize}[leftmargin=30pt]
    \item [$(\mathscr{R}_1)$] $\bm{\mathsf{H}}(\infty)$ is non-singular.
    \item [$(\mathscr{R}_2)$]  $\operatorname{rank}\left(\bm{\mathsf{H}}(s)\right)=n$, $\forall s\in \overline{\C}_+$.
\end{itemize}
\subsubsection{On Positive Realness~\cite{passivity}}\label{subsec:SPR} Let $\bm{\mathsf{H}}(s)\in\R_\mathrm{p}(s)^{n\times n}$, with Hermitian part $\bm{\mathsf{H}}^{\mathrm{Re}}(s)=\tfrac12\bigl(\bm{\mathsf{H}}(s)+\bm{\mathsf{H}}(s)^*\bigr)$. Then $\bm{\mathsf{H}}(s)$ is \emph{positive real} (PR) if it is analytic with $\bm{\mathsf{H}}^{\mathrm{Re}}(s)\succeq\zero$ on $\{s\in\C:\operatorname{Re}(s)>0\}$, i.e., on ${\C}_+$. (A complex function is analytic at a point if it is differentiable at every point in a small open  neighborhood surrounding it.) It is \emph{strictly positive real} (SPR) if $\bm{\mathsf{H}}(s-\epsilon)$ is PR for some $\epsilon>0$, i.e., if it is analytic with $\bm{\mathsf{H}}^{\mathrm{Re}}(s)\succeq\zero$ on $\{s\in\C:\operatorname{Re}(s)>-\epsilon\}$, on a half-plane strictly containing $\overline{\C}_+$.
\section{Power Network Modeling}\label{sec:linearized_network}
In this section, we begin with a brief description of the power network and summarize different dynamic regimes, network types, and operating conditions for which we seek tailored variants of VPD. Next, we present the nonlinear differential algebraic model that describes the dynamics of line currents and nodal power injections. Finally, we derive a frequency-domain model to relate (small-signal variations in) power and voltage variables.
\subsection{Topology, Constitution, \& Signal Convention}\label{subsec:topology_details}
The power network is represented by a connected graph $\mathcal{G}=(\mathcal{N},\mathcal{E})$, where
$N=|\mathcal{N}|$ and $E=|\mathcal{E}|$ are the numbers of buses and transmission lines, respectively. Collect nodes with known voltage phasors in $\mathcal{M}\ne\varnothing$ ($N_\mathcal{M}=\vert \mathcal{M}\vert$) and nodes with unknown voltage phasors (to be estimated) in $\mathcal{L}=\mathcal{N}\setminus{\mathcal{M}}$ ($N_\mathcal{L}=\vert \mathcal{L}\vert$). An arbitrary orientation is assigned to each edge. For $e\in\mathcal{E}$, let $f(e)$ and $t(e)$ denote its \emph{from} and \emph{to} buses, respectively. The edge-to-node incidence matrix is denoted $\boldsymbol{M}^{\mathcal{NE}}\in\mathbb{R}^{N\times E}$ and it has entries
\begin{align*}
    \boldsymbol{M}^{\mathcal{NE}}_{(m,e)}
    =
    \begin{cases}
        +1, & m=f(e),\\
        -1, & m=t(e),\\
        0,  & \text{otherwise}.
    \end{cases}
    \label{eq:incidence_el}
\end{align*} 
Let $\me = \bm M^\mathcal{NE}[:,e]\in\R^{N}$ denote the $e$-th column of the incidence matrix. Consider the subset $\mathcal{N}'\subseteq\mathcal{N}$  with cardinality $N'$. The edge-to-node incidence matrix for this subset is denoted $\bm M^\mathcal{NE}_{\mathcal N'}\in\mathbb R^{N'\times E}$. This includes, as rows, ones from $\bm M^\mathcal{NE}$ corresponding to all nodes that belong to the subset, i.e., $\bm M^\mathcal{NE}_{\mathcal N'}=
 \bm M^{\mathcal{NE}}[\mathcal N',:]$. Signals will be described in a direct-quadrature ($\mathrm{dq}$) reference frame; hence, we will frequently reference the Kronecker-lifted incidence matrix: $\boldsymbol{M}    =\boldsymbol{M}^{\mathcal{NE}}\otimes\Imat_2    \in\mathbb{R}^{2N\times 2E}$.

The per-unit resistance, per-unit reactance, and resistance-to-reactance ratio of edge $e\in\mathcal E$ are given by $r_e, x_e,\gamma_e=\frac{r_e}{x_e}$, respectively. (See Appendix~\ref{app:line_dynamic}.) Collect all instances of $\gamma_e$ in vector $\bm \gamma$. Kronecker-lifted line parameters are collected in $\bm{r}=\diag\bigl(\{r_e\}_{e\in\mathcal{E}}\bigr)\otimes\Imat_2$ (for resistance) and $\bm{x}=\diag\bigl(\{x_e\}_{e\in\mathcal{E}}\bigr)\otimes\Imat_2$ (for reactance).
The susceptance-weighted network Laplacian is given by
\begin{equation}\label{eq:lambda}
    \bm\Lambda= \bm M^{\mathcal{NE}}\dg(\{x^{-1}_e\}_{e\in\mathcal E}){\bm M^{\mathcal{NE}\top}},
\end{equation}
with $\bm{\Lambda}_{\mathcal{XY}}=\bm M^{\mathcal{NE}}_\mathcal{X}\dg(\{x^{-1}_e\}_{e\in\mathcal E}){\bm M_\mathcal{Y}^{\mathcal{NE}\top}}$, $\mathcal{X}, \mathcal{Y}\in \{\mathcal{L},\mathcal{M}\}$. 

All electrical signals are expressed in per unit on a suitable base. Large-signal (nonlinear) variables are written with  uppercase symbols, their small-signal counterparts with the corresponding lowercase symbols, and equilibrium (nominal steady-state) values with $\overline{(\cdot)}$. Frequently referenced signals include $\bm{I}, \bm{i}, \overline{\bm{I}}$: line currents (nodal current injections are obtained via pre-multiplication by $\bm M$); $\vert\bm{V}\vert, \vert\bm v\vert, \vert\overline{\bm{V}}\vert$ nodal-voltage magnitudes; $\bm{\Theta}, \bm \theta, \overline{\bm{\Theta}}$: nodal-voltage phases; $\bm{P}, \bm p, \overline{\bm{P}}$: nodal active-power injections; $\bm{Q}, \bm q, \overline{\bm{Q}}$: nodal reactive-power injections. The unit phasor at angle $\Theta$ is denoted by 
$\bm{r}(\Theta)=[\cos\Theta~~\sin\Theta]^\top$, and $\bm{r}(\bm\Theta)=\vect(\bm r(\Theta_m)_{m\in\mathcal N})$. 
The vector of nodal-voltage phasors, $\bm V$, can be compactly represented as the following function of magnitudes and phases:
\begin{equation}\label{eq:nonlinear_voltage_map}
 \bm V =\bigl(\diag(\bVmag)\otimes\Imat_2\bigr) \bm r(\bm{\Theta}).
\end{equation}
Currents and voltages are modeled in the global $\mathrm{dq}$ frame established at electrical radian synchronous frequency $\omega_\mathrm{s}$; nodal voltage at the $n$-th node is given by $\bm{V}_n=[V^\mathrm{d}_n~~V^\mathrm{q}_n]^\top\in\R^2$. Similar decomposition holds for the line currents. 

With these preliminaries in place, we revisit the circuit in Example~\ref{ex:namesake_1} and derive the linear relationship between voltage-phasor magnitudes and phases around a nominal solution via direct manipulation of~\eqref{eq:voltage_divider_example}.
\begin{example}\label{ex:namesake_2} Consider the circuit in Fig.~\ref{fig:divider} with edges $\mathsf{Z}_k(s)=r_{e_k}+\tfrac{1}{\omega_\mathrm{s}} x_{e_k}s$, $k\in\{\ell,m\}$. Persist with the operating condition $P_\ell = Q_\ell = 0$. Denote nominal values of $V_m, V_\ell$ by $\overline{V}_m, \overline{V}_\ell$. Resolving ~\eqref{eq:voltage_divider_example} into $\mathrm{dq}$ components, $V_k^\mathrm{d}=\vert V_k\vert\cos\Theta_k$ and
$V_k^\mathrm{q}=\vert V_k\vert\sin\Theta_k$, $k\in\{\ell,m\}$, yields
\begin{equation}\label{eq:vd_polar}
\begin{bmatrix}V^\mathrm{d}_\ell\\ V^\mathrm{q}_\ell\end{bmatrix}
=\big(\bm{\mathsf{Z}}_{e_m}^{-1}+\bm{\mathsf{Z}}_{e_\ell}^{-1}\big)^{-1}\bm{\mathsf{Z}}_{e_m}^{-1}
\begin{bmatrix}V^\mathrm{d}_m\\ V^\mathrm{q}_m\end{bmatrix},
\end{equation}
where $\bm{\mathsf{Z}}_{e_k}(s)=x_{e_k}\big(\mathsf{n}_{e_k}(s)\Imat_2+\Jmat\big)$, with $\mathsf{n}_{e_k}(s)=\tfrac{1}{\omega_\mathrm{s}}s+\gamma_{e_k}$.
We linearize~\eqref{eq:vd_polar} around the operating point obtained by setting $s=0$, and obtain the following relationship 
\begin{equation}\label{eq:vd_lin}
\begin{bmatrix}\theta_\ell\\ \vmag{\ell}\end{bmatrix}
=\Big(\big(\bm{\mathsf{Z}}_{e_m}^{-1}+\bm{\mathsf{Z}}_{e_\ell}^{-1}\big)\bm a\Big)^{-1}
\bm{\mathsf{Z}}_{e_m}^{-1}\bm b
\begin{bmatrix}\theta_m\\ \vmag{m}\end{bmatrix},
\end{equation}
where $\bm a=\bigl[\,\Vmagb{\ell}\Jmat\bm r(\overline{\Theta}_\ell)~~\bm r(\overline{\Theta}_\ell)\,\bigr]$ and $\bm b=\bigl[\,\Vmagb{m}\Jmat\bm r(\overline{\Theta}_m)~~\bm r(\overline{\Theta}_m)\,\bigr]$.
The steps involved in arriving at~\eqref{eq:vd_lin} are not trivial (indeed, we do not show several intermediate manipulations). Furthermore, the development hinges on availability of the desired relationship between nodal voltages~\eqref{eq:vd_polar} (equivalently,~\eqref{eq:voltage_divider_example}). With all that, the final expression does not feature power injections. Our objective is to address these limitations; i.e., we will offer a generalized approach to recover relationships of the form~\eqref{eq:vd_lin} that accommodates power injections. The approach will tailor to arbitrary topologies without requiring the underlying relationship between voltages.~~\hfill$\blacksquare$
\end{example}
\subsection{Variants}\label{subsec:categorization}
Dynamic regimes, network types, and operating conditions of interest in power-systems analysis are frequently referenced in the remainder; qualitative descriptions follow. First, we consider two distinct dynamic regimes that relate to preservation of line dynamics.  
\begin{itemize}[leftmargin=30pt]
    \item [$\mathsf{[EM]}$] Electro-magnetic: Line dynamics represented without any approximations.
    \item [$\mathsf{[QS]}$] Quasi-static: Line dynamics discarded by setting $s=0$ rendering them algebraic.
\end{itemize}
Next, we have the following variants related to constitutive resistive and inductive elements in the lines: 
\begin{itemize}[leftmargin=30pt]
    \item [$\mathsf{[HN]}$] Heterogeneous network: $r/x$ ratio can be different in all lines, i.e., all entries of $\bm\gamma$ are potentially distinct. 
    \item [$\mathsf{[UN]}$] Uniform network: $r/x$  ratio has to be the same in all lines, $\bm\gamma=\gamma\one, \gamma\in \R_{>0}$.
    \item [$\mathsf{[LN]}$] Lossless network: Resistive effects are assumed to be negligible rendering $\bm{\gamma}=\zero$.
    \end{itemize}
Finally, we consider two distinct operating conditions corresponding to nominal values of nodal injections/withdrawals.
\begin{itemize}[leftmargin=30pt]
\item [$\mathsf{[AL]}$] Arbitrary loading: General case represented by arbitrary nodal current injection $\bm{M}\overline{\bm{I}}\in\R^{2N}$. This denotes any steady-state operating condition obtained by the steady-state solution of the network dynamics.
\item [$\mathsf{[LL]}$] Light loading: A steady-state operating condition where active- and reactive-power injections at $\mathcal{L}$ nodes are negligible. This can be equivalently described by the constraint  $\bm{M}_\mathcal{L}\overline{\bm{I}}=\zero$.
\end{itemize}
The most representative and high-fidelity variant corresponds to the trio represented by: electromagnetic dynamic regime~$\mathsf{[EM]}$ with heterogeneous network~$\mathsf{[HN]}$ along with arbitrary loading~$\mathsf{[AL]}$. On the other hand, we will find subvariants involving~$\mathsf{[QS]}$ present analytical convenience.  

\subsection{Large-signal Network Dynamics \& Linearization}
The large-signal network-dynamics model comprises the per-unit line-current dynamics with nodal voltages as input, which, in the synchronous $\mathrm{dq}$ frame, are given by:
\begin{subequations}\label{eq:nonlinear_power_map}
\begin{equation}\label{eq:stacked-dynamics}
    \tfrac{\mathrm{d}}{\mathrm{d}t}{\bm{I}}= -\omega_\mathrm{s}\bigl(\diag(\bm\gamma)\otimes\Imat_2+\bm{J}_{E})\bm{I}+\omega_\mathrm{s}\bm{x}^{-1}\bm{M}^\top\bm{V},
\end{equation}
and the per-unit active- and reactive-power injections expressed in terms of line currents and nodal voltages:
\begin{align}\label{eq:P_nonlinear}
 \bm P
 &= \bSig_N\bigl(\bm V\odot\bm M\bm{I}\bigr),\\\label{eq:Q_nonlinear}
 \bm Q
 &= \bSig_N\bigl(\bm V\odot\bm J_N\bm M\bm{I}\bigr).
\end{align}
\end{subequations}
See Appendix~\ref{app:line_dynamic} for a derivation of~\eqref{eq:nonlinear_power_map} beginning with SI-valued line dynamics in all three phases. At the very outset, we remark that in certain restrictive settings, direct manipulation of~\eqref{eq:stacked-dynamics} can provide $\bm V_\mathcal{L}$ as a function of $\bm V_\mathcal{M}$~\cite{Caliskan_kron}.\footnote{Restrict attention to~$\mathsf{[UN]}$ so that $\bm \gamma = \gamma \one$ in~\eqref{eq:stacked-dynamics}. Premultiplying~\eqref{eq:stacked-dynamics} by $\bm M_\mathcal{L}$ and solving for the $\mathcal L$-rows of $\bm V$ from~\eqref{eq:stacked-dynamics} for $\bm V_\mathcal{L}$ gives
\begin{equation*}
\bm V_\mathcal{L}=\bigl(\bm D\otimes\Imat_2\bigr)\bm V_\mathcal{M}
+\bigl(\bm\Lambda_\mathcal{LL}^{-1}\otimes\Imat_2\bigr)\Bigl(\tfrac{1}{\omega_\mathrm{s}}\tfrac{\mathrm{d}}{\mathrm{d}t}+\gamma\Imat_{2N_\mathcal{L}}+\bm J_{N_\mathcal{L}}\Bigr)\bm M_\mathcal{L}\bm I,
\end{equation*}
where $\bm D=-\bm\Lambda_\mathcal{LL}^{-1}\bm\Lambda_\mathcal{LM}$ (see~\eqref{eq:lambda}). This is the $\mathrm{dq}$-frame counterpart of~\cite[(14)]{Caliskan_kron} with \textit{internal} (\textit{boundary}, respectively) nodes in~\cite{Caliskan_kron} interpreted as $\mathcal{L}$ nodes ($\mathcal{M}$ nodes, respectively) here. In addition to the restriction on network type, the above formulation features contributions of $\mathcal{L}$-bus current injections but not power injections. (Incorporating the latter in an explicit fashion is far from obvious if not intractable).}

Notably,~\eqref{eq:nonlinear_power_map} is a nonlinear state-space model. Linearizing around an equilibrium $(\overline{\bm{I}},\overline{\bm{V}})$ given by the solution of:
\begin{subequations}\label{eq:steadystate_fbar_vbar}
  \begin{align} \label{eq:I_bar}
\overline{\bm{I}}&=\bigl(\diag(\bm\gamma)\otimes\Imat_2+\bm{J}_{E})^{-1}\bm{x}^{-1}\bm{M}^\top\overline{\bm V}, \\
    \overline{\bm P}
 &= \bSig_N\bigl(\overline{\bm V}\odot\bm M\overline{\bm{I}}\bigr),\\
 \overline{\bm Q}
 &= \bSig_N\bigl(\overline{\bm V}\odot\bm J_N\bm M\overline{\bm{I}}\bigr),
\end{align}  
\end{subequations}
reveals the following dynamics for $\bm{i} = \bm{I} -  \overline{\bm{I}}$:
\begin{align}\label{eq:general_linearization}
 \tfrac{\mathrm{d}}{\mathrm{d}t}\bm i&=-\omega_\mathrm{s}\bigl(\diag(\bm\gamma)\otimes\Imat_2+\bm{J}_{E})\bm{i}+\omega_{\rm s}\bm{x}^{-1}
    \bm M^\top\bm J_{\bm V}\begin{bmatrix}\bm\theta\\\bvmag\end{bmatrix},\end{align}
where $\bm J_{\bm V}\in\R^{2N\times 2N}$ captures sensitivities of nodal voltages with respect to their phase and magnitude, and it is given by
\begin{equation}\label{eq:Jnu}
\bm J_{\bm V}=\bigl[~\dg(\bm J_N\overline{\bm V})~\bSig_N^\top\ \ \ \dg\bigl(\bm r(\overline{\bm\Theta})\bigr)\bSig_N^\top~\bigr].
\end{equation}
Furthermore, we obtain the following linear output relation for power perturbations $\bm p, \bm q$:
\begin{align}\label{eq:p,q state-space}
 \begin{bmatrix}\bm p\\\bm q\end{bmatrix}&=\bm{U}_{\bm{V}}\bm{M}\bm{i}+\bJ_{\bm{I}\bm V}\begin{bmatrix}\bm\theta\\\bvmag\end{bmatrix},
\end{align}
where $\bm{U}_{\bm V},\bJ_{\bm{I}\bm V} \in\R^{2N\times 2N}$ are given by
\begin{align}
    \bm{U}_{\bm V}&=\begin{bmatrix}
\boldsymbol{\Sigma}_{N}~\mathrm{dg}(\overline{\boldsymbol{V}}) \\
\boldsymbol{\Sigma}_{N}~\mathrm{dg}(\overline{\boldsymbol{V}})~\boldsymbol{J}_{N}
\end{bmatrix}, \label{eq:U_v} \\
\bJ_{\bm{I}\bm V} &=
 \begin{bmatrix}
  \bSig_N\diag(\bm{M}\overline{\bm{I}})\\
  \bSig_N\diag(\bm J_N\bm{M}\bm{\overline{\bm{I}}})
 \end{bmatrix}
 \bm J_{\bm{V}}.\label{eq:Jiv}
\end{align}
\subsection{Network-dynamics Transfer-function Matrix}\label{subsec: generalized_model_derv}
The frequency-domain relationship between $\bm p(s),\bm q(s)$ and $\bm \theta(s),|\bm v|(s)$ under zero initial perturbations is captured by
\begin{equation}
 \begin{bmatrix}\bm p(s)\\\bm q(s)\end{bmatrix}= \mathbf{\bm{\mathsf{J}}}(s;\bm\gamma,\overline{\bm{I}},\overline{\bm{V}})\begin{bmatrix}\bm\theta(s)\\\bvmag(s)\end{bmatrix},
\label{eq:general_transfer_matrix}
\end{equation}
where ${\bm{\mathsf{J}}}(s;\bm\gamma,\overline{\bm{I}},\overline{\bm{V}})$ is the \textit{network-dynamics transfer-function matrix}. This construct generalizes the power-flow Jacobian to the frequency domain for arbitrarily loaded networks with heterogeneous lines examined in the electromagnetic transient dynamic regime, i.e., $\mathsf{[EM]}$-$\mathsf{[HN]}$-$\mathsf{[AL]}$. Considering $\mathsf{[QS]}$-$\mathsf{[HN]}$-$\mathsf{[AL]}$, the network-dynamics transfer-function matrix,  $\bm{\mathsf{J}}(0;\bm{\gamma},\overline{\bm I},\overline{\bm{V}})$, is exactly the power-flow Jacobian~\cite{Mozlan}. 

For developments that follow, we will find it useful to write:
\begin{equation}\label{eq:general_transfer_definition}
   \bm{ \mathsf J}(s;\bm\gamma,\overline{\bm{I}},\overline{\bm{V}})= \bm{\mathsf J}'(s;\bm\gamma,\overline{\bm{V}})+\bJ_{\bm{I}\bm V},
\end{equation}
where, we recall $\bm J_{\bm{IV}}$ is defined in~\eqref{eq:Jiv}, and
\begin{align}\label{eq:Tprime_def}
  \bm{\mathsf{J}}'(s;\bm\gamma,\overline{\bm{V}})&= \bm{U}_{\bm V}\bm{M}\bm{\mathsf{E}}(s;\bm\gamma)\bm{M}^\top\bm{J}_{\bm V}.
 \end{align}
 Above, $\bm{\mathsf{E}}(s;\bm{\gamma})=\blkdg\left(\{\bm{\mathsf{E}}_e(s;\gamma_e)\}_{e\in\mathcal{E}}\right)$ is the \textit{edge-dynamics transfer-function matrix} with individual entries:
\begin{align}\label{eq:Ge_def}
\bm{\mathsf{E}}_e(s;\gamma_e)&=\omega_\mathrm{s}^2 x_e^{-1} \mathsf{d}_e^{-1}(s;\gamma_e)\bigl(\mathsf{n}_e(s;\gamma_e)\Imat_2-\Jmat\bigr),
\end{align}
where transfer functions $\mathsf{n}_e(s;\gamma_e), \mathsf{d}_e(s;\gamma_e)$ that appear in the numerator and denominator are:
\begin{align}
    \mathsf{n}_e(s;\gamma_e) & = \tfrac{1}{\omega_{\rm s}}s+\gamma_e \label{eq:zero_of_trf},\\
      \mathsf{d}_e(s;\gamma_e) &= \omega_\mathrm{s}^2(\mathsf{n}^2_e(s;\gamma_e)+1) \label{eq:pole_trf}.
 \end{align}
See Appendix~\ref{app:alternative} for a detailed formulation of  $\bm{\mathsf J}(s;\bm\gamma,\overline{\bm{I}},\overline{\bm{V}})$, making explicitly clear which of its sub-blocks relate $\bm p-\bm\theta$ dynamics, and similarly for $\bm q-\bm \theta$, $\bm p-\vert\bm v\vert$, and $\bm q-\vert\bm v\vert$ dynamics. We will find these useful in arriving at  extensions of VPD.
\section{Existence, Realization, \& Variants}\label{sec:VPD}
In this section, we establish conditions under which routine manipulations of~\eqref{eq:general_transfer_matrix} recover $\bm{\theta}_\mathcal{L}$, $\vert\bm{v}_\mathcal{L}\vert$ as a function of pertinent entries of $\bm{\mathsf{J}}(s;\bm\gamma,\overline{\bm{I}},\overline{\bm{V}})$, $\bm{p}$, $\bm q$, and  $\bm{\theta}_\mathcal{M}$, $\vert\bm{v}_\mathcal{M}\vert$. Following this, we dwell on how to ensure realizability of the formulation. Finally, a few variants that invoke the typical power-systems analysis modeling assumption of quasi-static dynamic regime are examined in greater detail. 

\subsection{Existence}\label{subsec:existence}
Simultaneous row and column permutations effected via permutation matrix $\bm{W}\in\R^{2N\times2N}$ allow expressing~\eqref{eq:general_transfer_matrix} as
\begin{equation}
\begin{bmatrix}\bm p_{\mathcal L}(s)\\\bm q_\mathcal{L}(s)\\\bm p_{\mathcal M}(s)\\\bm q_\mathcal{M}(s)\end{bmatrix}
 =
 \bm{W}\bm{\mathsf{J}}(s;\bm\gamma,\overline{\bm{I}},\overline{\bm{V}})\bm{W}^\top \begin{bmatrix}\bm \theta_{\mathcal L}(s)\\ \vert \bm v_\mathcal{L}\vert(s)\\\bm\theta_\mathcal{M}(s)\\\vert\bm v_{\mathcal M}\vert(s)\end{bmatrix}.
 \label{eq:partitioned_transfer}
\end{equation}
Writing $\bm{W}=[\bm{W}^\top_\mathcal{L}~\bm{W}^\top_\mathcal{M}]^\top$ where $\bm{W}_\mathcal{L}\in \R^{2N_\mathcal{L}\times 2 N}$ and $\bm{W}_\mathcal{M}\in \R^{2(N-N_\mathcal{L})\times 2N}$ yields: 
\begin{equation}\label{eq:subblock}
   \bm{W}\bm{\mathsf{J}}(s;\bm\gamma,\overline{\bm{I}},\overline{\bm{V}})\bm{W}^\top=\begin{bmatrix}
    \bm{W}_\mathcal{L}\bm{\mathsf{J}}\bm{W}^\top_\mathcal{L}&  \bm{W}_\mathcal{L}\bm{\mathsf{J}}\bm{W}^\top_\mathcal{M}\\
    \bm{W}_\mathcal{M}\bm{\mathsf{J}}\bm{W}^\top_\mathcal{L}&  \bm{W}_\mathcal{M}\bm{\mathsf{J}}\bm{W}^\top_\mathcal{M}
\end{bmatrix}, 
\end{equation}
where arguments of $\bm{\mathsf{J}}(s;\bm\gamma,\overline{\bm{I}},\overline{\bm{V}})$ are dropped for brevity on the right-hand side. To contain notation, we introduce
\begin{equation}
    \bm{\mathsf{J}}_\mathcal{XY}(s) = \bm{W}_\mathcal{X}\bm{\mathsf{J}}(s;\bm\gamma,\overline{\bm{I}},\overline{\bm{V}})\bm{W}^\top_\mathcal{Y},~~\mathcal{X},\mathcal{Y}\in\{\mathcal{L},\mathcal{M}\}, 
\end{equation}
and note that these can be expressed as
\begin{align}\label{eq:subblock_generic}
\bm{\mathsf{J}}_\mathcal{XY}(s)  &= \bm U_{\bm V\mathcal X}\bm M_\mathcal{X}\bm{\mathsf{E}}(s;\bm\gamma)\bm M^\top_\mathcal{Y}\bm J_{\bm V\mathcal Y} +\bm{W}_\mathcal{X}\bm J_{\bm{IV}}\bm{W}_{\mathcal{Y}}^\top, \hspace{-.2cm}\\\label{eq:UV,x}
  \bm U_{\bm V\mathcal X}&=\begin{bmatrix}
\bSig_{N_\mathcal{X}}~\dg(\overline{\bm V}_\mathcal{X})\\
\bSig_{N_\mathcal{X}}~\dg(\overline{\bm V}_\mathcal{X})~\bm J_{N_\mathcal{X}}
\end{bmatrix},\\\label{eq:JV,x}
\bm J_{\bm V\mathcal X}&=\bigl[~\dg(\bm J_{N_\mathcal{X}}\overline{\bm V}_\mathcal{X})~\bSig_{N_\mathcal{X}}^\top\ \ \ \dg\bigl(\bm r(\overline{\bm\Theta}_\mathcal{X})\bigr)\bSig_{N_\mathcal{X}}^\top~\bigr],
\end{align}
where  $\overline{\bm V}_\mathcal{X}=\vect(\overline{\bm V}_m)_{m\in\mathcal X}$, $\bm r(\overline{\bm\Theta}_\mathcal{X})=\vect(\bm r(\overline{\Theta}_m))_{m\in\mathcal X}$, and $\bm M_\mathcal{X}=\bm{M}_\mathcal{X}^{\mathcal{NE}}\otimes\Imat_2$. 

With these preliminaries in place, we can isolate and express $\bm{\theta}_\mathcal{L}$, $\vert\bm{v}_\mathcal{L}\vert$ from~\eqref{eq:partitioned_transfer} as follows:
\begin{equation}\label{eq:ideal_vpd}
    \begin{bmatrix}
   \bm \theta_{\mathcal L}(s)\\ \vert \bm{v}_\mathcal{L}\vert(s)  
 \end{bmatrix}
 =\bm{\mathsf{J}}^{-1}_\mathcal{LL}(s)\begin{bmatrix}
     \bm p_{\mathcal L}(s)\\\bm q_\mathcal{L}(s)
 \end{bmatrix} - \bm{\mathsf{J}}^{-1}_\mathcal{LL}(s)\bm{\mathsf{J}}_\mathcal{LM}(s)\begin{bmatrix}
      \bm \theta_\mathcal{M}(s)\\\vert\bm v_{\mathcal M}\vert(s)
   \end{bmatrix},
\end{equation}
where $\bm{\mathsf{J}}_\mathcal{LL}(s)$, $\bm{\mathsf{J}}_\mathcal{LM}(s)$ are obtained from~\eqref{eq:subblock_generic} with the instantiations $\mathcal{X}=\mathcal{Y}=\mathcal{L}$, and $\mathcal{X}=\mathcal{L}, \mathcal{Y}=\mathcal{M}$, respectively. The expression~\eqref{eq:ideal_vpd} is the sought-after~\textit{voltage-phasor divider}. (Note the structural conformity~\eqref{eq:ideal_vpd} shares with~\eqref{eq:ideal_vpd_primer}; in particular, $\bm{\mathsf{J}}_{\nu \rho}(s) = \bm{\mathsf{J}}^{-1}_\mathcal{LL}(s)$ and $\bm{\mathsf{J}}_{\nu \nu}(s) = - \bm{\mathsf{J}}^{-1}_\mathcal{LL}(s)\bm{\mathsf{J}}_\mathcal{LM}(s)$.) 

Before proceeding further, we revisit Example~\ref{ex:namesake_2}. We develop VPD and recover the expression in~\eqref{eq:vd_lin} in the special case where power constraints are ignored.

\begin{example}\label{ex:name_sake_3}
Consider the circuit in Fig.~\ref{fig:divider} with the return terminal of $\mathsf{Z}_\ell(s)$ as the reference node. Then $\mathcal{N}=\{\ell,m\}$, $\mathcal{L}=\{\ell\}$, $\mathcal{M}=\{m\}$, and $\mathcal{E}=\{e_m,e_\ell\}$, with $e_m$ oriented from $m$ to $\ell$ and $e_\ell$ from $\ell$ to the reference node. The required ingredients to obtain the general VPD formula are $\bm{\bm{\mathsf{J}}}_\mathcal{LL},\bm{\bm{\mathsf{J}}}_\mathcal{LM} $. From~\eqref{eq:subblock_generic}, we note these are given by: 
\begin{align*}
    \bm{\mathsf{J}}_\mathcal{LL} &= \bm U_{\bm V\ell}\big(\bm{\mathsf{E}}_{e_m}+\bm{\mathsf{E}}_{e_\ell}\big)\bm J_{\bm V\ell}+\bm W_\mathcal{L}\bJ_{\bm{I}\bm V}\bm W^\top_\mathcal{L}, \\
    \bm{\mathsf{J}}_\mathcal{LM} &= -\bm U_{\bm V\ell}~\bm{\mathsf{E}}_{e_m}\bm J_{\bm Vm},
\end{align*}
where $\bm{\mathsf{E}}_{e_k}$ follows from~\eqref{eq:Ge_def}, $\bm{W}_\mathcal{L}=\Imat_2\otimes \bm e_1^\top$, $\bm U_{\bm V\ell}$, $\bm J_{\bm V\ell}$, and $\bm J_{\bm Vm}$ follow from~\eqref{eq:UV,x}--\eqref{eq:JV,x}. With $\overline{P}_\ell=\overline{Q}_\ell=0$ (i.e., $\bm W_\mathcal{L}\bJ_{\bm{I}\bm V}\bm W^\top_\mathcal{L}=\zero$) and $p_\ell=q_\ell=0$,~\eqref{eq:ideal_vpd} resolves to
\begin{equation}\label{eq:namesake_JLL_JLM}
\begin{bmatrix}\theta_\ell\\ \vmag{\ell}\end{bmatrix}
=\Big(\big(\bm{\mathsf{E}}_{e_m}+\bm{\mathsf{E}}_{e_\ell}\big)\bm J_{\bm V\ell}\Big)^{-1}\bm{\mathsf{E}}_{e_m}\bm J_{\bm Vm}
\begin{bmatrix}\theta_m\\ \vmag{m}\end{bmatrix}.
\end{equation} Substitutions reveal this is precisely~\eqref{eq:vd_lin}. 
Evidently, using~\eqref{eq:ideal_vpd}, we can also accommodate instances where $\overline{P}_\ell\neq0,\overline{Q}_\ell\neq 0$, $p_\ell\neq 0, q_\ell\neq0$, thereby achieving the full characterization for the circuit in Fig.~\ref{fig:divider}.~\hfill$\blacksquare$
\end{example}
While our generalized VPD expression in~\eqref{eq:ideal_vpd} uncovers the sought-after relationship between voltage phasors in complementary sets, unless $\bm{\mathsf{J}}^{-1}_\mathcal{LL}(s)$ corresponds to a stable and causal LTI system, one grapples with the key question of whether it can be realized with ease. We address this question next.
\subsection{Realization}
For~\eqref{eq:ideal_vpd} to be realizable, a causal and stable LTI system ought to generate $[\bm \theta_{\mathcal L}(s)^\top,\vert \bm v_\mathcal{L}(s)\vert^\top ]^\top$ as output. In other words, we need $\bm{\mathsf{J}}_{\mathcal{LL}}^{-1}(s)\in \mathcal{RH}_\infty \subset \R^{2N_\mathcal{L}\times 2N_\mathcal{L}}_\mathrm{p}(s)$.\footnote{Recall $\mathcal{RH}_\infty$ captures proper (hence aligning with causal systems) and stable transfer functions; $\R_\mathrm{p}$ captures proper transfer functions.} Keeping this requirement in mind, revisit the pertinent sufficient conditions $(\mathscr{R}_1)$--$(\mathscr{R}_2)$ in Section~\ref{subsec:MIMO_def}. 
In particular, if $\bm{\mathsf{J}}_\mathcal{LL}(\infty)$ is required to be non-singular then $(\mathscr{R}_1)$ holds; and if $\Jl\in\mathcal{RH}_\infty$ and  $\forall s\in\overline{\C}_+$, $\operatorname{rank}(\Jl)=2N_\mathcal{L}$, then $(\mathscr{R}_2)$ holds.

While sufficient and verifiable, conditions $(\mathscr{R}_1)$--$(\mathscr{R}_2)$ are not particularly insightful in identifying conformal network attributes, operating conditions, and dynamic regimes under which $\bm{\mathsf{J}}^{-1}_{\mathcal{LL}}(s)\in\mathcal{RH}_\infty$. It so turns out that sensitivity matrix $\bm{W}_\mathcal{L}\bm{J}_{\bm{IV}}\bm{W}^\top_\mathcal{L}$ is key to interpretability in this context and ensuring realizability further requires introducing exogenous dynamics that modify the general VPD expression. To arrive at a variant of~\eqref{eq:ideal_vpd} that can always be realized, we will leverage the following result. 
\begin{lemma}\label{lemma:MIMO_att}
    Let $\gamma_e>0$, $\forall e\in\mathcal{E}$, and $\Vmagb{\ell}>0$, $\forall \ell\in\mathcal{L}$. Consider~\eqref{eq:subblock_generic} for $\mathcal{X}=\mathcal{Y}=\mathcal{L}$  with the assumption $\bm{W}_\mathcal{L}\bm{J}_{\bm{IV}}\bm{W}^\top_\mathcal{L}=\zero$.  Then, $\bm{\mathsf{J}}_\mathcal{LL}(s)$ can be approximated by
    \begin{equation}\label{eq:W_LJW_L-mod}
        \bm{\mathsf{J}}'_\mathcal{LL}(s)= \bm U_{\bm V\mathcal L}\bm M_\mathcal{L}\bm{\mathsf{E}}(s;\bm\gamma)\bm M^\top_\mathcal{L}\bm J_{\bm V\mathcal L},
   \end{equation}
   for which the following hold true:
   \begin{itemize}[leftmargin=30pt]
    \item [$(\mathscr{R}'_1)$] $\bm{\mathsf{J}}'_\mathcal{LL}(\infty)$ is singular. In particular, as $s\to\infty$,  $\bm{\mathsf{J}}'_\mathcal{LL}(s)$ decays as $s^{-1}$, i.e., $ \bm{\mathsf{J}}'_\mathcal{LL}(s)=\mathcal{O}(s^{-1})$ as $s\to\infty$.
    \item [$(\mathscr{R}'_2)$]  $\bm{\mathsf{J}}'_\mathcal{LL}(s)\in \mathcal{RH}_\infty \subset \R^{2N_\mathcal{L}\times 2N_\mathcal{L}}_\mathrm{p}(s)$, with $\operatorname{rank}(\bm{\mathsf{J}}'_\mathcal{LL}(s))=2N_\mathcal{L}$, $\forall s\in\overline{\C}_+$.
\end{itemize}
\end{lemma}
\begin{proof}
    See Appendix~\ref{app:MIMO_att}.
\end{proof}
Lemma~\ref{lemma:MIMO_att} introduces an approximate network-dynamics transfer-function matrix $\bm{\mathsf{J}}'_\mathcal{LL}(s)$ to circumvent the realizability challenge introduced by $\bm{\mathsf{J}}_\mathcal{LL}(s)$. Conditions $(\mathscr{R}_1')$ and $(\mathscr{R}_2')$ imply that $\bm{\mathsf{J}}'_\mathcal{LL}(s)$ meets $(\mathscr{R}_2)$ but violates $(\mathscr{R}_1)$. At first glance, therefore, it appears we are only halfway to our goal. We complete the picture via engineering exogenous dynamics. To that end, consider the following result. 
\begin{theorem}\label{thm:VPD_main}
    There exists $\bm{\mathsf{G}}(s)\in\mathcal{RH}_\infty$ with $\bm{\mathsf{G}}(0)=\Imat$ and $\bm{\mathsf{G}}(\infty)=\zero$ such that
   \begin{equation}
            \bm{\mathsf{G}}(s)\bm{\mathsf{J}}'^{-1}_\mathcal{LL}(s)\in\mathcal{RH}_\infty.
            \end{equation}
\end{theorem}
\begin{proof} 
By $(\mathscr{R}_2')$, all finite poles of $\bm{\mathsf{J}}'^{-1}_\mathcal{LL}(s)$ lie in $\C\setminus\overline{\C}_+$. By $(\mathscr{R}_1')$, however, $\bm{\mathsf{J}}'^{-1}_\mathcal{LL}(s)=s~\bm{K}_\infty^{-1}+\mathcal{O}(1)$, so $\bm{\mathsf{J}}'^{-1}_\mathcal{LL}(s)\notin\R^{2N_\mathcal{L}\times2N_\mathcal{L}}_\mathrm{p}(s)$. Now, take any $\bm{\mathsf{G}}(s)\in\mathcal{RH}_\infty$ with $\bm{\mathsf{G}}(s)=\mathcal{O}(s^{-k})$ for some $k\in\mathbb{Z}_{>0}$, which implies $\bm{\mathsf{G}}(\infty)=\zero$. Then $\bm{\mathsf{G}}(s)\bm{\mathsf{J}}'^{-1}_\mathcal{LL}(s)=\mathcal{O}(s^{1-k})$ is proper with all poles in $\C\setminus\overline{\C}_+$, i.e., it belongs to $\mathcal{RH}_\infty$. Finally, since $\bm{\mathsf{G}}(s)\bm{\mathsf{J}}'^{-1}_\mathcal{LL}(s)$ approximates $\bm{\mathsf{J}}'^{-1}_\mathcal{LL}(s)$, unity DC gain, $\bm{\mathsf{G}}(0)=\Imat$, is imposed to preserve the steady-state relationship.\end{proof}
The above result circumvents the challenge in establishing $\bm{\mathsf{J}}^{-1}_\mathcal{LL}(s)\in\mathcal{RH}_\infty$. In particular, we identify a constraint on the most general setting (i.e., $\bm{W}_\mathcal{L}\bm{J}_{\bm{IV}}\bm{W}^\top_\mathcal{L}=\zero$) and establish the existence of an exogenous dynamical system (i.e., $\bm{\mathsf{G}}(s)$), which, when taken together with $\bm{\mathsf{J}}'_\mathcal{LL}(s)$, paves the way to an approximate-but-realizable version of~\eqref{eq:ideal_vpd}. 
\subsubsection{Approximate-but-Realizable VPD}\label{subsec:A-B-R}
Consider the following expression obtained using the discussion above
\begin{equation}\label{eq:vtg_ph_3}
\begin{bmatrix}
   {\bm \theta}_{\mathcal L}(s)\\ \vert {\bm v}_\mathcal{L}\vert (s) 
 \end{bmatrix}
 \approx\bm{\mathsf{G}}(s)\bm{\mathsf{J}}'^{-1}_\mathcal{LL}(s)\left(\begin{bmatrix}
     \bm p_{\mathcal L}(s)\\\bm q_\mathcal{L}(s)
 \end{bmatrix}
   -\bm{\mathsf{J}}_{\mathcal{LM}}(s)\begin{bmatrix}
       \bm \theta_\mathcal{M}(s)\\\vert\bm v_{\mathcal M}\vert(s)
   \end{bmatrix}\right).
\end{equation}
Comparing~\eqref{eq:Tprime_def} and~\eqref{eq:W_LJW_L-mod}, we have $\bm{\mathsf{J}}'_\mathcal{LL}(s)=\bm{W}_\mathcal{L}\bm{\mathsf{J}}'(s;\bm\gamma,\overline{\bm{V}})\bm{W}^\top_\mathcal{L}$, and per the statement of Theorem~\ref{thm:VPD_main}, there exists a $\bm{\mathsf{G}}(s)$ such that $\bm{\mathsf{G}}(s)\left(\bm{W}_\mathcal{L}\bm{\mathsf{J}}'(s;\bm\gamma,\overline{\bm{V}})\bm{W}^\top_\mathcal{L}\right)^{-1}$ is guaranteed to be realizable. While we have arrived at a certifiably realizable version of VPD, we have done so at the expense of the simplifying assumption $\bm{W}_\mathcal{L}\bm{J}_{\bm{IV}}\bm{W}^\top_\mathcal{L}=\zero$. The question to ponder then, is whether this is justifiable and holds any physical meaning. In fact, it emerges that the restriction $\bm{W}_\mathcal{L}\bm{J}_{\bm{IV}}\bm{W}^\top_\mathcal{L}=\zero$ aligns directly with the light-load $\mathsf{[LL]}$ operating condition. Recall from Section~\ref{subsec:categorization} that in this operating condition, nodal current injections at the $\mathcal{L}$-nodes are zero, i.e., $\bm{M}_\mathcal{L}\overline{\bm{I}}=\zero$. Indeed, from~\eqref{eq:Jiv}, we get:
\begin{equation*}
\bm{W}_\mathcal{L}\bm{J}_{\bm{IV}}\bm{W}^\top_\mathcal{L}=\zero \Leftrightarrow \bm{M}_\mathcal{L}\overline{\bm{I}}=\zero. \end{equation*}

To summarize,~\eqref{eq:W_LJW_L-mod} is \textit{exact} only for~$\mathsf{[LL]}$. However, it can be applied to other loading conditions by \textit{approximating}~$\mathsf{[AL]}$ with~$\mathsf{[LL]}$ to arrive at~\eqref{eq:vtg_ph_3} which is guaranteed to be realizable. 
\subsubsection{Parameterization of \texorpdfstring{$\bm{\mathsf{G}}(s)$}{G(s)}}
Recall from Theorem~\ref{thm:VPD_main} that we require $\bm{\mathsf{G}}(0)=\Imat$, and  $\bm{\mathsf{G}}(\infty)=\zero$. Since this aligns with attributes of a low-pass filter, we investigate the following form for $\bm{\mathsf{G}}(s)$ without loss of generality:
\begin{equation}\label{eq:causal_filter}
\bm{\mathsf{G}}(s)=\big(\tfrac{\omega_\mathrm{c}}{s+\omega_\mathrm{c}}\big)^{k}\Imat,~\omega_\mathrm{c}>0,~k\in\mathbb{Z}_{>0}.
\end{equation}
Two parameters need to be determined to fully specify $\bm{\mathsf{G}}(s)$: the order, $k$, and the cut-off frequency, $\omega_\mathrm{c}$. We comment on these individually next. 
\subsubsection*{Choice of $k$} The order $k$ has to be picked such that
\begin{equation}\label{eq:causal_cond}
    \big(\tfrac{\omega_\mathrm{c}}{s+\omega_\mathrm{c}}\big)^{k}\bm{\mathsf{J}}'^{-1}_\mathcal{LL}(s)\in\mathcal{RH}_\infty\subset\R^{2N_\mathcal{L}\times 2N_\mathcal{L}}_\mathrm{p}(s).
\end{equation}
To evaluate when the above holds, recall the discussion in  Section~\ref{subsec:MIMO_def} and let $\bm{K}_\infty$ be the high-frequency approximation of $s^\zeta\bm{\mathsf{J}}'_\mathcal{LL}(s)$. Per~\eqref{eq:K_inf} (see  Appendix~\ref{app:MIMO_att}), $\zeta=1$ and
\begin{equation*}
\bm{K}_\infty=\lim_{s\to\infty}s~\bm{\mathsf{J}}'_\mathcal{LL}(s)
=\omega_\mathrm{s}\bm U_{\bm V\mathcal L}\bm M_\mathcal{L}\bm x^{-1}\bm M^\top_\mathcal{L}\bm J_{\bm V\mathcal L},
\end{equation*}
which is non-singular. Consequently, $\bm{\mathsf{J}}'_\mathcal{LL}(s)=s^{-1}\bm{K}_\infty+\mathcal{O}(s^{-2})$, and therefore, $\bm{\mathsf{J}}'^{-1}_\mathcal{LL}(s)=s\bm{K}_\infty^{-1}+\mathcal{O}(1)$. With $\bm{\mathsf{G}}(s)$~\eqref{eq:causal_filter}, 
$\big(\tfrac{\omega_\mathrm{c}}{s+\omega_\mathrm{c}}\big)^{k}\bm{\mathsf{J}}'^{-1}_\mathcal{LL}(s)=\omega_\mathrm{c}^{k}s^{1-k}\bm{K}_\infty^{-1}+\mathcal{O}(s^{-k})$. Since the finite poles of $\bm{\mathsf{J}}'^{-1}_\mathcal{LL}(s)$ lie in $\C\setminus\overline{\C}_+$ (see $(\mathscr{R}'_2)$ in Lemma~\ref{lemma:MIMO_att}) and those of $\bm{\mathsf{G}}(s)$ lie at $-\omega_\mathrm{c}$,~\eqref{eq:causal_cond} holds for every $k\in\mathbb{Z}_{>0}$. Here $k=1$ yields a proper realization, $k\geq2$ yields a strictly proper one, and $k=0$ is excluded because it violates $\bm{\mathsf{G}}(\infty)=\zero$. Therefore, it suffices to use $k=1$ in~\eqref{eq:causal_filter}. 
\subsubsection*{Choice of $\omega_\mathrm{c}$} The cut-off frequency $\omega_\mathrm{c}$ should be higher than the bandwidth of control systems associated with energy-conversion interfaces at the nodes and lower than the frequency range at which the noise associated with measurement of signals $\bm{p}_\mathcal{L}(t)$, $\bm{q}_\mathcal{L}(t)$, $\bm{\theta}_\mathcal{M}(t)$, and $\vert\bm{v}_\mathcal{M}\vert(t)$, are present. Then, the approximate-but-realizable VPD~\eqref{eq:vtg_ph_3} can be expected to deliver accuracy on par with~\eqref{eq:ideal_vpd}.

\begin{figure}[!t]
    \centering
   \subfloat[]{\includegraphics[width=0.49\columnwidth]{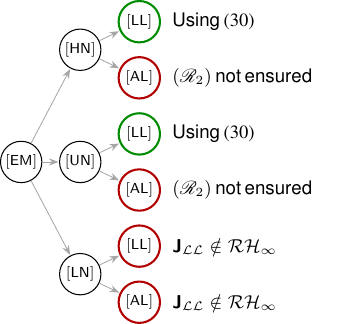}%
      \label{fig:tree-EM}}\hfill
    \subfloat[]{\includegraphics[width=0.49\columnwidth]{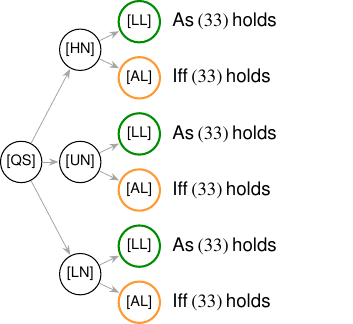}%
      \label{fig:tree-QS}}
\caption{Categorizing realizability for different variants.}
    \label{fig:tree-diagram}
\end{figure}

The general VPD expression~\eqref{eq:ideal_vpd} can be customized to obtain variants that apply to the various dynamic regimes, network types, and operating conditions introduced in Section~\ref{subsec:categorization}. All possible combinations that emerge therefrom are illustrated in Fig.~\ref{fig:tree-diagram} with categorizations rooted in electromagnetic-transient $\mathsf{[EM]}$ and quasi-static $\mathsf{[QS]}$ dynamic regimes. Of the lot, the most general setting, $\mathsf{[EM]}$-$\mathsf{[HN]}$-$\mathsf{[AL]}$, presented realizability challenges and prompted the development of the approximate-but-realizable VPD aligning with  $\mathsf{[EM]}$-$\mathsf{[HN]}$-$\mathsf{[LL]}$. Variants involving $\mathsf{[QS]}$ present notably fewer realization-related hurdles. We see why next. 
 
\subsection{Variants Involving $\mathsf{[QS]}$}
The quasi-static $\mathsf{[QS]}$ dynamic regime lends itself to several tractable subvariants, which we discuss next. First, we point out that all these subvariants are realizable if and only if 
\begin{equation}\label{eq:eig_QS}
   \det\big(\bm{\mathsf{J}}_\mathcal{LL}(0;\bm{\gamma},\bm{\overline{ I}},\overline{\bm{V}})\big)\neq 0,
\end{equation}
since the network-dynamics transfer-function matrix reduces to a static operator in this dynamic regime.  Swathes of power-systems analysis literature (spanning linearization, power flow, stability analysis) consider networks with uniform line characteristics operating in quasi-steady state, i.e., $\mathsf{[QS]}$-$\mathsf{[UN]}$. An additional assumption that is common in such settings is that prudent operation ensures flat voltage magnitudes and small angle differences across buses. These can be encoded within our formulation via the linearization $\overline{\bm V}_m=|V_0|\bm r(\Theta_0)$, $\forall m\in\mathcal{N}$, with $|V_0|>0$ aligning with the operating condition $\bm{\overline{I}} = \bm 0$---a rather severe interpretation of $\mathsf{[LL]}$. Notably, VPD is guaranteed to be realizable in~$\mathsf{[QS]}$-$\mathsf{[UN]}$-$\mathsf{[LL]}$ since~\eqref{eq:eig_QS} always holds. To see this, consider that the network-dynamics transfer-function matrix is given by 
\begin{align*}
   &\bm{\mathsf{J}}_\mathcal{LL}(0;\gamma\one,\overline{\bm I},\overline{\bm V}) =\bm U_{{\bm V}\mathcal L}\bm M_{\mathcal L}\bm{\mathsf E}(0;\gamma\one)\bm M_{\mathcal L}^\top\bm J_{{\bm V}\mathcal L}, \\
   &\text{where} \quad \bm M_{\mathcal L}\mathsf E(0;\gamma\mathbf1)\bm M_{\mathcal L}^{\top}
 =\bm \Lambda_{\mathcal{LL}}\otimes
   \frac{\gamma\Imat_2-\Jmat}{1+\gamma^2}.
\end{align*}
Note that, $\bm{\Lambda}_\mathcal{LL}$ in $\bm M_{\mathcal L}\bm{\mathsf E}(0;\gamma\mathbf1)\bm M_{\mathcal L}^{\top}$, is positive definite for a connected graph with $x_e>0$ and a nonempty $\mathcal{M}$ set, and $\det(\frac{\gamma\Imat_2-\Jmat}{1+\gamma^2})=\tfrac{1}{1+\gamma^2}>0$. Both factors are therefore
invertible, including at $\gamma=0$. By definition, $\bm U_{{\bm V}\mathcal L},\bm J_{{\bm V}\mathcal L}$ are also invertible for nonzero $\mathcal{L}$-bus voltages. In sum, these aspects establish invertibility of $\bm{\mathsf{J}}_\mathcal{LL}(0;\gamma\one,\overline{\bm I},\overline{\bm V})$. Manipulations of~\eqref{eq:ideal_vpd}, leveraging~\eqref{eq:Tblock}, reveal:
\begin{align}
 \bm\theta_\mathcal L&=\bm D\bm\theta_\mathcal M
  +\vert V_0\vert^{-2}\bm\Lambda_\mathcal{LL}^{-1}(\bm p_\mathcal L-\gamma\bm q_\mathcal L),
  \label{eq:QVPD_theta}\\
 \vert\bm v_\mathcal L\vert&=\bm D\vert\bm v_\mathcal M\vert
  +\vert V_0\vert^{-1}\bm\Lambda_\mathcal{LL}^{-1}(\gamma\bm p_\mathcal L+\bm q_\mathcal L),
  \label{eq:FD_vmag_loads}
\end{align}
where $\vert V_0\vert$ is the flat voltage profile assumed to persist across the network, $\bm{D}=-\bm{\Lambda}^{-1}_\mathcal{LL}\bm{\Lambda}_{\mathcal{LM}}$, $\bm{\Lambda}_{\mathcal{XY}}=\bm M^{\mathcal{NE}}_\mathcal{X}\dg(\{x^{-1}_e\}_{e\in\mathcal E}){\bm M_\mathcal{Y}^{\mathcal{NE}\top}}$, $\mathcal{X}, \mathcal{Y}\in \{\mathcal{L},\mathcal{M}\}$. (See~\eqref{eq:lambda}.) Common power-flow linearizations developed for distribution networks and the original frequency-divider equation can be derived from~\eqref{eq:QVPD_theta}--\eqref{eq:FD_vmag_loads}. 

\subsubsection*{Connections to Power flow in Distribution Networks}
For a radial distribution network, collecting the $\mathrm{PQ}$ buses in$~\mathcal{L}$ and denoting the feeder head to be node $m$,~\eqref{eq:QVPD_theta}-\eqref{eq:FD_vmag_loads} reduce to
\begin{align}
   \bm\theta_\mathcal L&=\theta_m\one
  +\vert \overline{V}_m\vert^{-2}\bm\Lambda_\mathcal{LL}^{-1}(\bm p_\mathcal L-\gamma\bm q_\mathcal L),
  \label{eq:QVPD_theta_radial}\\
 \vert \bm v_\mathcal L\vert&=\vert v_m\vert\one
  +\vert \overline{V}_m\vert^{-1}\bm\Lambda_\mathcal{LL}^{-1}(\gamma\bm p_\mathcal L+\bm q_\mathcal L),
  \label{eq:FD_vmag_loads_radial}  
\end{align}
where $\theta_m$, $\vert v_m\vert$ denote the perturbation in the voltage-phasor of the feeder head, and $\vert \overline{V}_m\vert$, its steady-state magnitude. Following the theme of linearized power-flow models for radial networks,~\eqref{eq:QVPD_theta_radial}--\eqref{eq:FD_vmag_loads_radial} recover the LinDistFlow-type linear coupled model for phases and magnitudes of $\mathrm{PQ}$ buses~\cite[(25), (23)]{Bolognani_powerflow}.

\subsubsection*{Arriving at Frequency Divider~\cite{milano2016frequency}}
Assuming differentiable power injections/withdrawals, differentiate~\eqref{eq:QVPD_theta} to obtain: 
\begin{equation}\label{eq:FD_theta}
 \bomega_\mathcal L=\bm D\bomega_\mathcal M
 +\vert V_0\vert^{-2}\bm\Lambda_\mathcal{LL}^{-1}~s\bigl(\bm p_\mathcal L-\gamma\bm q_\mathcal L\bigr).
\end{equation}
Impose additional restrictions presumed in~\cite{milano2016frequency}: i)~lossless network $\mathsf{[LN]}$, $\gamma = 0$, ii)~$\vert V_0\vert=1~[\mathrm{pu}]$, iii)~$\mathcal M$ set exclusively contains the internal-emf nodes of buses with synchronous generators (i.e., $\bm\omega_\mathcal{M}$ denotes the deviation of rotor frequency from the nominal), iv)~$\mathcal L$-set nodes are characterized by
$\bm p_\mathcal{L}=\bm{q}_\mathcal{L}=\zero$. Then,~\eqref{eq:FD_theta} reduces to $  \bm{\omega}_\mathcal{L}=\bm D\bm{\omega}_\mathcal{M}$, which aligns with~\cite[(14)]{milano2016frequency}. 
   
\section{Case Studies}\label{sec:cases}
Our case studies examine the modified IEEE $39$-bus system shown in Fig.~\ref{fig:dspf_voltage_phasor_reconstruction} with heterogeneous resources including grid-forming (GFM) IBRs, grid-following (GFL) IBRs, and synchronous generators (SGs). Four variants are considered: $\mathsf{[EM]}$-$\mathsf{[HN]}$-$\mathsf{[AL]}$, $\mathsf{[EM]}$-$\mathsf{[HN]}$-$\mathsf{[LL]}$, $\mathsf{[QS]}$-$\mathsf{[HN]}$-$\mathsf{[AL]}$, and $\mathsf{[QS]}$-$\mathsf{[LN]}$-$\mathsf{[LL]}$ with an eye towards illustrating realizability challenges in the most general setting (i.e., $\mathsf{[EM]}$-$\mathsf{[HN]}$-$\mathsf{[AL]}$) and accuracy tradeoffs across $\mathsf{[EM]}$ and $\mathsf{[QS]}$ subvariants. 

First, we investigate the pole-zero structure of network-dynamics transfer-function matrices associated with the two $\mathsf{[EM]}$ variants to demonstrate the need for the approximate-but-realizable VPD expression~\eqref{eq:vtg_ph_3}. Next, we evaluate voltage phasors revealed by VPD for $\mathsf{[EM]}$-$\mathsf{[HN]}$-$\mathsf{[LL]}$, $\mathsf{[QS]}$-$\mathsf{[HN]}$-$\mathsf{[AL]}$, and $\mathsf{[QS]}$-$\mathsf{[LN]}$-$\mathsf{[LL]}$ against EMT simulations under a three-phase fault and forced load oscillations. A detailed discussion of errors and computational effort rounds off the section. 

For numerical validation, $\mathrm{dq0}$ EMT simulations are performed in the~\textsc{PowerSimulationsDynamics.jl} (PSID.jl) Toolbox~\cite{lara2023powersimulationsdynamics}. In all, the system comprises five $13$th-order SGs, two $15$th-order GFM inverters, and three $16$th-order GFL inverters. The network has $46$ $RL$ lines, each with two $\mathrm{dq}$ current states.\footnote{PSID.jl source code and software releases:~\url{https://github.com/NREL-Sienna/PowerSimulationsDynamics.jl/releases}. All pertinent information such as the modified IEEE $39$-bus network data, line and resource parameters, and EMT simulation signals is available at~\url{https://github.com/DamolaMicheal/VPD-IEEE39-EMT-Testbed}.}

\begin{figure}[!t]
    \centering
    \includegraphics[
        width=\columnwidth,
        draft=false
    ]{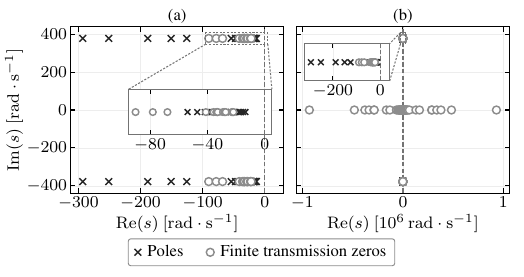}
    \caption{Poles and finite transmission zeros of (a)~$\bm{\mathsf{J}}'_\mathcal{LL}$ and (b)~$\bm{\mathsf{J}}_\mathcal{LL}$. The right-most transmission zeros of $\bm{\mathsf{J}}'_\mathcal{LL}$ are at $-22.3\pm j377$~$[\mathrm{rad}\cdot\mathrm{s}^{-1}]$, while $\bm{\mathsf{J}}_\mathcal{LL}$ features $30$ transmission zeros in $\overline{\C}_+$.}
    \label{fig:vpd_pole_zero_comparison}
\end{figure}

\begin{figure}[!t]
\centering
\includegraphics[width=\columnwidth]{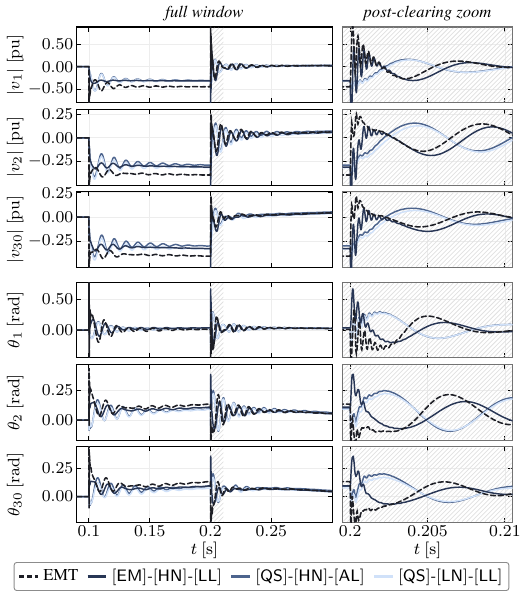}
\caption{Estimated voltage phasors at selected $\mathcal{L}$ buses for a three-phase-to-ground fault at the midpoint of line $1$--$2$, applied at $t=0.10$~$[\mathrm{s}]$ and cleared after $100$~$[\mathrm{ms}]$ by tripping line $1$--$2$. (Left): full
window; (Right): post-clearing zoom (shaded), on the same vertical scale.
The approximate-but-realizable VPD for $\mathsf{[EM]}$-$\mathsf{[HN]}$-$\mathsf{[LL]}$ is
implemented using~\eqref{eq:vtg_ph_3}, with
$\bm{\mathsf{G}}(s)=\frac{\omega_\mathrm{c}}{s+\omega_\mathrm{c}}\Imat$ and
$\omega_\mathrm{c}=2\pi\times275$~$[\mathrm{rad}\cdot\mathrm{s}^{-1}]$.}
\label{fig:ieee39_fault_reconstruction_combined}
\end{figure}

\subsection{Examining Realizability}\label{subsec:cases_analytical}
The approximate-but-realizable VPD is centered around network-dynamics transfer-function matrix $\bm{\mathsf{J}}'_{\mathcal{LL}}(s)$~\eqref{eq:W_LJW_L-mod} related to~$\mathsf{[EM]}$-$\mathsf{[HN]}$-$\mathsf{[LL]}$. This was developed recognizing the challenge in ascertaining realizability of $\bm{\mathsf{J}}_{\mathcal{LL}}^{-1}(s)$ associated with the general $\mathsf{[EM]}$-$\mathsf{[HN]}$-$\mathsf{[AL]}$ case. Poles and finite transmission zeros of, in this instance, $64\times64$ transfer-function matrices $\bm{\mathsf{J}}_{\mathcal{LL}}(s)$ and $\bm{\mathsf{J}}'_{\mathcal{LL}}(s)$ are plotted in Fig.~\ref{fig:vpd_pole_zero_comparison}. We see both have the same poles, per the line-current dynamics~\eqref{eq:Ge_def}, but different finite transmission zeros. Notably, $\bm{\mathsf{J}}'_{\mathcal{LL}}(s)$ has no finite transmission zeros in $\overline{\mathbb{C}}_+$, justifying its usage in~\eqref{eq:vtg_ph_3}. 

\subsection{EMT Simulations}\label{subsec:cases_emt}
We investigate two disturbance scenarios to compare the reconstruction performance of VPD in the
$\mathsf{[EM]}$-$\mathsf{[HN]}$-$\mathsf{[LL]}$, $\mathsf{[QS]}$-$\mathsf{[HN]}$-$\mathsf{[AL]}$, and $\mathsf{[QS]}$-$\mathsf{[LN]}$-$\mathsf{[LL]}$ cases. Traces from select $\mathcal{L}$-buses are reported across the board given space considerations; inferences are translatable.  

\subsubsection{Scenario $1$: Three-phase-to-ground fault}
A three-phase-to-ground fault is applied at the midpoint of transmission line~$1$--$2$, near the GFL IBR at Bus~$30$, at $0.10~[\mathrm{s}]$ and cleared after $100~[\mathrm{ms}]$, at $0.20~[\mathrm{s}]$, by tripping the line. Figure~\ref{fig:ieee39_fault_reconstruction_combined} compares traces recovered from VPD variants with those sourced from the EMT simulations. During the fault-on interval ($0.10~[\mathrm{s}] \leq t \leq 0.20~[\mathrm{s}]$),
all VPD variants exhibit significant errors due to fault-induced large-signal deviations from the nominal operating point. Despite the topology change following fault clearing, \textsf{[EM]}--\textsf{[HN]}--\textsf{[LL]} provides the closest agreement with EMT. The quasi-static variants exhibit larger phase and amplitude discrepancies, with $\mathsf{[QS]}$-$\mathsf{[LN]}$-$\mathsf{[LL]}$ also generally underestimating the voltage-magnitude oscillations. The improved agreement of the $\mathsf{[EM]}$ variant highlights the importance of retaining line-current dynamics when contending with fast voltage-phasor transients.

\begin{figure}[!t]
\centering
\includegraphics[width=\columnwidth]{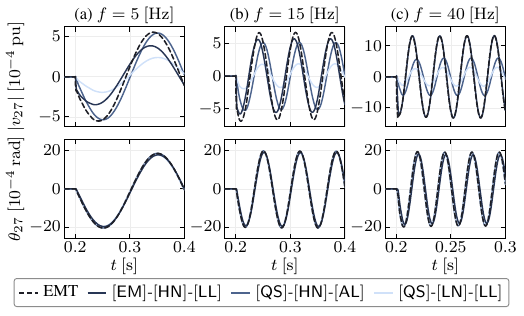}
\caption{Estimated voltage phasors at $\mathcal{L}$ Bus~$27$ under forced oscillations induced by a sinusoidal load disturbance
$p_{27}(t)=0.1\sin(2\pi f(t-0.2))$~$[\mathrm{pu}]$ with (a)~$f=5$~$[\mathrm{Hz}]$, (b)~$f=15$~$[\mathrm{Hz}]$,
and (c)~$f=40$~$[\mathrm{Hz}]$. Windows: $0.18~[\mathrm{s}] \le t\le 0.40~[\mathrm{s}]$ for $f\in\{5,15\}$~$[\mathrm{Hz}]$
and $0.19~[\mathrm{s}]\le t\le 0.30~[\mathrm{s}]$ for $f=40$~$[\mathrm{Hz}]$. The approximate-but-realizable
VPD for $\mathsf{[EM]}$-$\mathsf{[HN]}$-$\mathsf{[LL]}$ is implemented using~\eqref{eq:vtg_ph_3}, with
$\bm{\mathsf{G}}(s)=\frac{\omega_\mathrm{c}}{s+\omega_\mathrm{c}}\Imat$ and
$\omega_\mathrm{c}=2\pi\times250$~$[\mathrm{rad}\cdot\mathrm{s}^{-1}]$.}
\label{fig:bus27_fastosc_rreconstruction_combined}
\end{figure}

\subsubsection{Scenario $2$: Forced load oscillation} Sinusoidal active-power disturbances, $p_{27}(t)=0.1\sin(2\pi f(t-0.2))~[\mathrm{pu}]$, are applied at Bus~$27$ over $0.20~[\mathrm{s}]\leq t\leq0.40~[\mathrm{s}]$ for $f\in\{5,15,40\}~[\mathrm{Hz}]$. Such periodic load variations can excite power-system oscillations~\cite[Chapter 7]{kerci2026frequency}. As shown in Fig.~\ref{fig:bus27_fastosc_rreconstruction_combined}, all three variants reconstruct $\theta_{27}(t)$ comparatively well, but their voltage-magnitude estimates $\vert v_{27}\vert(t)$ differ appreciably. The angle relation~\eqref{eq:QVPD_theta} shows that active-power perturbations contribute directly to $\theta_{27}(t)$, helping explain the close agreement in the angle estimates. The simplified magnitude relation in~\eqref{eq:FD_vmag_loads} also depends on $p_{27}(t)$ through the term $\gamma p_{27}(t)$. Since the disturbance involves only active-power fluctuations, i.e., $q_{27}(t)=0$, setting $\gamma=0$ in $\mathsf{[QS]}$-$\mathsf{[LN]}$-$\mathsf{[LL]}$ removes this contribution, consistent with its underestimated voltage-magnitude oscillations. At $5~[\mathrm{Hz}]$, $\mathsf{[QS]}$-$\mathsf{[HN]}$-$\mathsf{[AL]}$ more closely reproduces the voltage-magnitude variations because it retains nominal-loading effects neglected by $\mathsf{[EM]}$-$\mathsf{[HN]}$-$\mathsf{[LL]}$. At $15~[\mathrm{Hz}]$ and $40~[\mathrm{Hz}]$, the $\mathsf{[EM]}$ variant performs better as line-current dynamics dominate.

\subsection{Error versus Computational Complexity}
Simulations were run on a $16$-core Intel Core Ultra 7 255H processor with $32$~$[\mathrm{GB}]$ RAM. The EMT simulations used PSID.jl's residual DAE model with the adaptive, variable-order BDF solver IDA ($10^{-8}$ absolute and relative tolerances).

In Scenario~$1$ (maximum EMT step $25~[\mathrm{\mu s}]$), $\mathsf{[EM]}$-$\mathsf{[HN]}$-$\mathsf{[LL]}$ attained the lowest root mean square errors (RMSEs), pooled across $\mathcal{L}$-buses $1$, $2$, and $30$ over $[0.1,0.5]$~$[\mathrm{s}]$: $0.0583$~$[\mathrm{pu}]$ in voltage magnitude, $32.35$~$[\mathrm{mrad}]$ in angle, and $0.0644$~$[\mathrm{pu}]$ in the complex phasor, i.e., $19$--$26\%$, approximately $46\%$, and $26$--$31\%$ lower than the $\mathsf{[QS]}$ variants. Application of VPD for $\mathsf{[EM]}$-$\mathsf{[HN]}$-$\mathsf{[LL]}$, $\mathsf{[QS]}$-$\mathsf{[HN]}$-$\mathsf{[AL]}$, and $\mathsf{[QS]}$-$\mathsf{[LN]}$-$\mathsf{[LL]}$ was approximately $7.79\times10^{2}$, $6.87\times10^{4}$, and $7.95\times10^{4}$ times faster, respectively, than $225.79$~$[\mathrm{s}]$ in EMT.

In Scenario~$2$, the complex-phasor RMSEs of $\vert V_{27}\vert\angle\Theta_{27}$ over $[0.2,0.4]$~$[\mathrm{s}]$ at $f=(5,15,40)$~$[\mathrm{Hz}]$ were, in units of $10^{-4}$~$[\mathrm{pu}]$, $(1.19,1.45,2.67)$, $(0.692,2.11,5.49)$, and $(1.79,2.66,5.63)$ for the same three variants, respectively. While $\mathsf{[QS]}$-$\mathsf{[HN]}$-$\mathsf{[AL]}$ was most accurate at $5$~$[\mathrm{Hz}]$, $\mathsf{[EM]}$-$\mathsf{[HN]}$-$\mathsf{[LL]}$ reduced RMSE by $31\%$ and $51\%$ at $15$ and $40$~$[\mathrm{Hz}]$, respectively. From $5$ to $40$~$[\mathrm{Hz}]$, its RMSE grew $2.2$-fold, versus $7.9$-fold for $\mathsf{[QS]}$-$\mathsf{[HN]}$-$\mathsf{[AL]}$, highlighting the growing influence of line dynamics at higher frequencies. At $5$~$[\mathrm{Hz}]$, EMT with a maximum step of $50~[\mathrm{\mu s}]$ required $6.91$~$[\mathrm{h}]$, whereas online VPD estimation of the $\mathcal{L}$-bus voltage phasors took $0.12$~$[\mathrm{s}]$. The high EMT cost stems from approximating the sinusoidal
load forcing using thousands of PSID \texttt{LoadChange}
perturbations at high resolution.

\section{Concluding Remarks and Future Work}\label{sec:conclusion}
Given a steady-state operating point, VPD allows one to estimate (small-signal deviations of) voltage magnitudes and phases at a subset of nodes in a network as a function of known voltage magnitudes and phases. This serves as a natural extension of the voltage divider rule to the form and function of power networks and common constitutive resources therein. Conditions under which the formulation is realizable with ease as a stable, causal, LTI system are outlined for the most general setting. Variations to accommodate dynamic regimes, line characteristics, and network loading conditions are also provided. Seeking a trade-off between ease and accuracy of realization, an approximate version of the general formula that is constrained by loading condition while retaining generality with respect to line dynamics and heterogeneity of line parameters is put forth. Future work is undeniably application centric with wide-area control, development of stability certificates, oscillation monitoring, dynamic security assessment, and root-cause analysis within immediate reach.

\appendix
\subsection{Arriving at the Large-signal Network-dynamics Model~\eqref{eq:nonlinear_power_map}}\label{app:line_dynamic}
In the natural reference frame, SI-valued currents on line $e\in\mathcal{E}$ (from node $f(e)$ to $t(e)$), ${\bm I}^{\mathrm{abc}\cdot\mathsf{SI}}_e \in\R^3$, have dynamics 
\begin{equation}\label{eq:app_abc}
L_e\tfrac{\mathrm{d}}{\mathrm{d}t}{\bm I}^{\mathrm{abc}\cdot\mathsf{SI}}_e=-R_e\bm I^{\mathrm{abc}\cdot\mathsf{SI}}_e+\bm V^{\mathrm{abc}\cdot\mathsf{SI}}_{f(e)}-\bm V^{\mathrm{abc}\cdot\mathsf{SI}}_{t(e)},
\end{equation}
where $R_e$ and $L_e$ are SI-valued line resistance and inductance, respectively, $\bm V^{\mathrm{abc}\cdot\mathsf{SI}}_m\in\R^3$ collects the phase-to-neutral voltages at bus~$m$.
Denote $\vartheta=\omega_\mathrm{s}t$ and $\vartheta^{\pm}=\vartheta\pm \tfrac{2\pi}{3}$. The amplitude-invariant Park's transformation can be captured by
\begin{equation}\label{eq:app_park}
\bm\Pi(\vartheta)=\tfrac{2}{3}
\begin{bmatrix}
\cos\vartheta & \cos\vartheta^{-} & \cos\vartheta^{+}\\
-\sin\vartheta & -\sin\vartheta^{-} & -\sin\vartheta^{+}
\end{bmatrix}.
\end{equation}
Multiplying both sides of~\eqref{eq:app_abc} by $\bm\Pi(\vartheta)$ yields corresponding dynamics involving global direct-quadrature ($\mathrm{dq}$) signals: $\bm I^{\mathrm{SI}}_e=\bm\Pi(\omega_\mathrm{s}t)\bm I^{\mathrm{abc}\cdot\mathsf{SI}}_e$ and $\bm V^{\mathrm{SI}}_m=\bm\Pi(\omega_\mathrm{s}t)\bm V^{\mathrm{abc}\cdot\mathsf{SI}}_m$:
\begin{equation}\label{eq:app_dq_SI}
L_e\tfrac{\mathrm{d}}{\mathrm{d}t}{\bm I}^{\mathrm{SI}}_e=-\bigl(R_e\Imat_2+\omega_\mathrm{s}L_e\Jmat\bigr)\bm I^{\mathrm{SI}}_e+\bm V^{\mathrm{SI}}_{f(e)}-\bm V^{\mathrm{SI}}_{t(e)}.
\end{equation}
Denote base values of current and voltage by  $I_\mathrm{b}$ and $V_\mathrm{b}$, respectively. Applying the change of coordinates $\bm I_e=\tfrac{1}{I_\mathrm{b}}\bm I^{\mathrm{SI}}_e$, $\bm V_m=\tfrac{1}{V_\mathrm{b}}\bm V^{\mathrm{SI}}_m$, we obtain the per-unit dynamical model:~\cite{Dhople-PerUnit-2023}
\begin{equation}\label{eq:app_edge}
\tfrac{\mathrm{d}}{\mathrm{d}t}\begin{bmatrix} I^{\mathrm{d}}_e\\  I^{\mathrm{q}}_e\end{bmatrix}
=-\omega_\mathrm{s}{\begin{bmatrix}\gamma_e & -1\\ 1 & \gamma_e\end{bmatrix}}
\begin{bmatrix}I^{\mathrm{d}}_e\\ I^{\mathrm{q}}_e\end{bmatrix}
+\tfrac{\omega_\mathrm{s}}{x_e}
\begin{bmatrix}V^{\mathrm{d}}_{f(e)}-V^{\mathrm{d}}_{t(e)}\\ V^{\mathrm{q}}_{f(e)}-V^{\mathrm{q}}_{t(e)}\end{bmatrix},
\end{equation}
where $r_e=\tfrac{R_eI_\mathrm{b}}{V_\mathrm{b}}$ and $x_e=\tfrac{\omega_\mathrm{s}L_eI_\mathrm{b}}{V_\mathrm{b}}$ are the per-unit resistance and reactance of line $e$. Recall that $\bm I=\vect(\bm I_e)_{e\in\mathcal{E}}$, with edges ordered as the columns of $\bm M^{\mathcal{NE}}$, and $\bm V=\vect(\bm V_m)_{m\in\mathcal{N}}$. Since $\me$ has $\pm1$ at $f(e), t(e)$, respectively, and zeros elsewhere, $(\me^\top\otimes\Imat_2)\bm V=\bm V_{f(e)}-\bm V_{t(e)}$. Stacked over $e\in\mathcal{E}$, these differences form $\bigl((\bm M^{\mathcal{NE}})^\top\otimes\Imat_2\bigr)\bm V=\bm M^\top\bm V$. Moreover, $\blkdg(\{\gamma_e\Imat_2+\Jmat\}_{e\in\mathcal{E}})=\diag(\bm\gamma)\otimes\Imat_2+\bm J_E$ and $\blkdg(\{x_e^{-1}\Imat_2\}_{e\in\mathcal{E}})=\bm x^{-1}$. In all, stacking~\eqref{eq:app_edge} over $e\in\mathcal{E}$ gives~\eqref{eq:stacked-dynamics}. Next, consider that current injection at the $n$-th node is given by $\sum_{e\in\mathcal{E}}(m_e)_n \bm I_e$. The corresponding injected active and reactive powers  are
\begin{equation}\label{eq:app_bus}
\begin{aligned}
\begin{bmatrix}P_n\\ Q_n\end{bmatrix}
&=\Vmag{n}\begin{bmatrix}\cos\Theta_n & \sin\Theta_n\\ \sin\Theta_n & -\cos\Theta_n\end{bmatrix}
\begin{bmatrix}\sum_{e\in\mathcal{E}}(m_e)_n I_e^\mathrm{d}\\ \sum_{e\in\mathcal{E}}(m_e)_n I_e^\mathrm{q}\end{bmatrix}.
\end{aligned}
\end{equation}
For $\bm a_n,\bm b_n\in\R^2$, introduce $\bm a=\vect(\bm a_n)_{n\in\mathcal{N}}$ and $\bm b=\vect(\bm b_n)_{n\in\mathcal{N}}$. Then, it follows that $\bSig_N(\bm a\odot\bm b)=\vect(\bm a_n^\top\bm b_n)_{n\in\mathcal{N}}$. Taking $\bm a=\bm V$ and $\bm b=\bm M\bm I$ stacks the first row of~\eqref{eq:app_bus} into~\eqref{eq:P_nonlinear}; taking $\bm b=\bm J_N\bm M\bm I$, whose $n$-th block is $\Jmat(\bm M\bm I)_n$, stacks the second row into~\eqref{eq:Q_nonlinear}.

\subsection{Detailed Formulation of~\eqref{eq:general_transfer_definition}}\label{app:alternative}
The structure of $\bm{\mathsf{J}}(s;\bm\gamma,\overline{\bm{I}},\overline{\bm{V}})$ allows us to explicitly state its partitioned form:
\begin{equation}\label{eq:Tblock}
    \bm{\mathsf{J}}(s;\bm\gamma,\overline{\bm{I}},\overline{\bm{V}})=\begin{bmatrix}
        \bm{\mathsf{J}}^\mathsf{p\theta}(s;\bm\gamma,\overline{\bm{I}},\overline{\bm{V}})&\bm{\mathsf{J}}^\mathsf{pv}(s;\bm\gamma,\overline{\bm{I}},\overline{\bm{V}})\\
        \bm{\mathsf{J}}^\mathsf{q\theta}(s;\bm\gamma,\overline{\bm{I}},\overline{\bm{V}})&\bm{\mathsf{J}}^\mathsf{qv}(s;\bm\gamma,\overline{\bm{I}},\overline{\bm{V}})
    \end{bmatrix},
\end{equation}
where each block matrix, $\bm{\mathsf{J}}^\mathsf{xy}(s;\bm{\gamma},\overline{\bm{I}},\overline{\bm{V}})$ with $\mathsf{x}\in\{\mathsf{p}, \mathsf{q}\}$, $\mathsf{y}\in\{\theta,\mathsf{v}\}$ is $N\times N$. The superscripts refer throughout to the small-signal input--output pair, e.g., $\bm{\mathsf{J}}^\mathsf{p\theta}$ maps $\bm\theta$ to $\bm p$.
The $(m,n)$-th element of $\bm{\mathsf{J}}^\mathsf{xy}(s;\bm\gamma,\overline{\bm{I}},\overline{\bm{V}})$ in~\eqref{eq:Tblock} is
\begin{equation}
\begin{cases}
{\mathsf{J}}^\mathsf{xy}_{e}(m,n), \quad m\neq n,\\
    \sum_{e\in\EE}~{\mathsf{J}}^\mathsf{xy}_{e}(m,n)\;+\;\bJ_{\bm{I}\bm V}^\mathsf{xy}(m,n), \quad m=n.
\end{cases}
\label{eq:Texact}
\end{equation}
Entries across different channels, $\mathsf{x}\in\{\mathsf{p}, \mathsf{q}\}$, $\mathsf{y}\in\{\theta,\mathsf{v}\}$, are
\begin{align*}
{\mathsf{J}}^\mathsf{p\theta}_{e}(m,n) &= (\me)_{m}(\me)_{n}\frac{\Vmagb{m}\Vmagb{n}}{x_{e}}~\frac{\omega_\mathrm{s}^{2}}{\mathsf{d}_{e}(s;\gamma_e)}~\mathsf{s}^{mn}_{e}(s;\gamma_e),\\
{\mathsf{J}}^\mathsf{pv}_{e}(m,n) &= (\me)_{m}(\me)_{n}\frac{\Vmagb{m}}{x_{e}}~\frac{\omega_\mathrm{s}^{2}}{\mathsf{d}_{e}(s;\gamma_e)}~\mathsf{c}^{mn}_{e}(s;\gamma_e),\\[3pt]
{\mathsf{J}}^\mathsf{q\theta}_{e}(m,n) &= -(\me)_{m}(\me)_{n}\frac{\Vmagb{m}\Vmagb{n}}{x_{e}}~\frac{\omega_\mathrm{s}^{2}}{\mathsf{d}_{e}(s;\gamma_e)}~\mathsf{c}^{mn}_{e}(s;\gamma_e),\\
{\mathsf{J}}^\mathsf{qv}_{e}(m,n) &=(\me)_{m}(\me)_{n} \frac{\Vmagb{m}}{x_{e}}~\frac{\omega_\mathrm{s}^{2}}{\mathsf{d}_{e}(s;\gamma_e)}~\mathsf{s}^{mn}_{e}(s;\gamma_e),
\end{align*}
where for an edge $e$ and endpoint buses $m,n\in\{f(e),t(e)\}$,
\begin{subequations}\label{eq:cs}
    \begin{align}
        \mathsf{c}^{mn}_{e}(s;\gamma_e) &= \mathsf{n}_{e}(s;\gamma_e)\cos\overline{\Theta}_{mn}-\sin\overline{\Theta}_{mn},\\
        \mathsf{s}^{mn}_{e}(s;\gamma_e) &= \mathsf{n}_{e}(s;\gamma_e)\sin\overline{\Theta}_{mn}+\cos\overline{\Theta}_{mn}.
    \end{align}
\end{subequations}
\subsection{Proof of Lemma~\ref{lemma:MIMO_att}}\label{app:MIMO_att}
We first establish pertinent attributes of constituent elements of $\bm{\mathsf{J}}'_\mathcal{LL}(s)$: $(\mathscr{A}_{\bm{\mathsf{E}}})$~$\bm{\mathsf{E}}(s;\bm\gamma)$ is SPR; $(\mathscr{A}_{\bm M_\mathcal{L}})$~$\ker(\bm M^\top_\mathcal{L})=\{\zero\}$; and $(\mathscr{A}_{\bm{U,J}})$~$\bm U_{\bm V\mathcal L}$, $\bm J_{\bm V\mathcal L}$ are non-singular.

$(\mathscr{A}_{\bm{\mathsf{E}}})$ {$\bm{\mathsf{E}}(s;\bm\gamma)$ is SPR}: We first show that $\bm{\mathsf{E}}_e$ is SPR, $\forall e\in\EE$. Consider its definition in~\eqref{eq:Ge_def}. Since $\Jmat^2=-\Imat_2$ and, per~\eqref{eq:zero_of_trf}--\eqref{eq:pole_trf}, $\mathsf{d}_e=\omega_\mathrm{s}^2(\mathsf{n}_e^2+1)$, we can rewrite it as $\bm{\mathsf{E}}_e=x_e^{-1}\bm{\mathsf{Z}}_e^{-1}$, where $\bm{\mathsf{Z}}_e=\mathsf{n}_e\Imat_2+\Jmat$. Let $\epsilon_e=\omega_\mathrm{s}\gamma_e>0$ and $\mathcal{D}_e=\{s\in\C:\operatorname{Re}(s)>-\epsilon_e\}$. The poles of $\bm{\mathsf{E}}_e$, i.e., the roots $-\gamma_e\omega_\mathrm{s}\pm j\omega_\mathrm{s}$ of $\mathsf{d}_e$, have real part $-\epsilon_e$ and hence lie outside $\mathcal{D}_e$; therefore, $\bm{\mathsf{E}}_e$ is analytic on $\mathcal{D}_e$. Furthermore, $\forall s\in\mathcal{D}_e$, $\operatorname{Re}(\mathsf{n}_e)=\gamma_e+\operatorname{Re}(s)/\omega_\mathrm{s}>0$. The Hermitian part of $\bm{\mathsf{E}}_e$, $\bm{\mathsf{E}}_e^{\mathrm{Re}}=\frac{1}{2x_e}\bigl(\bm{\mathsf{Z}}_e^{-1}+(\bm{\mathsf{Z}}_e^{-1})^*\bigr)$, has eigenvalues $\frac{\operatorname{Re}(\mathsf{n}_e)}{x_e\lvert\mathsf{n}_e\pm j\rvert^{2}}>0~\forall s\in\mathcal{D}_e$. Thus, $\bm{\mathsf{E}}_e^{\mathrm{Re}}\succ\zero$ on $\mathcal{D}_e$ and from the discussion in Section~\ref{subsec:SPR}, $\bm{\mathsf{E}}_e$ is SPR.
   
Next, we show that $\bm{\mathsf{E}}=\blkdg(\{\bm{\mathsf{E}}_e\}_{e\in\EE})$ is SPR. Let $\mathcal{D}=\bigcap_{e\in\EE}\mathcal{D}_e=\{s\in\C:\operatorname{Re}(s)>-\epsilon\}\supset\overline{\C}_+$, where $\epsilon=\min_{e\in\EE}\epsilon_e=\omega_\mathrm{s}\min_{e\in\EE}\gamma_e>0$. As $\mathcal{D}\subseteq\mathcal{D}_e$, $\forall e\in\EE$, every block $\bm{\mathsf{E}}_e$ is analytic with $\bm{\mathsf{E}}_e^{\mathrm{Re}}\succ\zero$ on $\mathcal{D}$. Hence, $\bm{\mathsf{E}}$ is analytic on $\mathcal{D}$, and since conjugate transposition preserves the block-diagonal structure, $\bm{\mathsf{E}}^{\mathrm{Re}}=\blkdg\big(\{\bm{\mathsf{E}}_e^{\mathrm{Re}}\}_{e\in\EE}\big)\succ \zero,~ \forall s\in\mathcal{D}$. Again, from the discussion in Section~\ref{subsec:SPR}, $\bm{\mathsf{E}}$ is SPR. 

$(\mathscr{A}_{\bm M_\mathcal{L}})$ $\ker(\bm M^\top_\mathcal{L})=\{\zero\}$: Let $\bm y\in\C^{N_\mathcal{L}}$ satisfy $(\bm M^{\mathcal{NE}}_{\mathcal L})^\top\bm y=\zero$, and introduce $\widetilde{\bm y}=[\bm y^\top~\zero^\top_{N_\mathcal{M}}]^\top \in\C^{N}$. Then, $(\bm M^{\mathcal{NE}})^\top\widetilde{\bm y}=(\bm M^{\mathcal{NE}}_{\mathcal L})^\top\bm y=\zero$. As $\mathcal{G}$ is connected, $\ker((\bm M^{\mathcal{NE}})^\top)= \operatorname{span}(\one_N)$. Therefore, $(\bm M^{\mathcal{NE}})^\top\widetilde{\bm y}=\zero$ implies $\widetilde{\bm y}\in\operatorname{span}(\one_N)$. By definition of $\widetilde{\bm y}$, this further implies $\bm y=\zero$, i.e., $\ker((\bm M_\mathcal{L}^{\mathcal{NE}})^\top)= \{\zero\}$. Consequently, $\ker(\bm{M}_\mathcal{L}^\top)=\{\zero\}$.

$(\mathscr{A}_{\bm{U,J}})$ {$\bm U_{\bm V\mathcal L}$, $\bm J_{\bm V\mathcal L}$ are non-singular}: With $\bm U_m=\Vmagb{m}[\bm r(\overline{\Theta}_m)~~\Jmat^\top\bm r(\overline{\Theta}_m)]^\top$, and $\bm J_m=[\Vmagb{m}\Jmat\bm r(\overline{\Theta}_m)~~\bm r(\overline{\Theta}_m)]$,~\eqref{eq:UV,x},~\eqref{eq:JV,x} show that $\bm U_{\bm V\mathcal L}$ and $\bm J_{\bm V\mathcal L}$ are, up to a row and a column permutation, respectively, $\blkdg(\{\bm U_m\}_{m\in\mathcal L})$ and $\blkdg(\{\bm J_m\}_{m\in\mathcal L})$. As $[\bm r(\overline{\Theta}_m)~~\Jmat\bm r(\overline{\Theta}_m)]$ is a rotation matrix, $\det\bm U_m=-\Vmagb{m}^2$ and $\det\bm J_m=-\Vmagb{m}$. Since $\Vmagb{m}>0$, $\forall m\in\mathcal{L}$, both $\bm U_{\bm V\mathcal L}$ and $\bm J_{\bm V\mathcal L}$ are non-singular. 

With $(\mathscr{A}_{\bm{\mathsf{E}}})$, $(\mathscr{A}_{\bm M_\mathcal{L}})$, and $(\mathscr{A}_{\bm{U,J}})$ at hand, we now prove $(\mathscr{R}_1')$--$(\mathscr{R}_2')$.

$(\mathscr{R}_1')$ From~\eqref{eq:Ge_def}--\eqref{eq:pole_trf}, $s\bm{\mathsf{E}}_e(s;\gamma_e)\to\omega_\mathrm{s}x_e^{-1}\Imat_2$ as $s\to\infty$. Hence, the high-frequency approximation of $s\bm{\mathsf{J}}'_\mathcal{LL}(s)$ is
\begin{equation}\label{eq:K_inf}
\bm{K}_\infty=\lim_{s\to\infty}s~\bm{\mathsf{J}}'_\mathcal{LL}(s)=\omega_\mathrm{s}\bm U_{\bm V\mathcal L}\bm M_\mathcal{L}\bm x^{-1}\bm M^\top_\mathcal{L}\bm J_{\bm V\mathcal L}.
\end{equation}
Since $\bm x\succ\zero$ and $\ker(\bm{M}_\mathcal{L}^\top)=\{\zero\}$ (see $(\mathscr{A}_{\bm M_\mathcal{L}})$), $\bm M_\mathcal{L}\bm x^{-1}\bm M^\top_\mathcal{L}\succ\zero$. Together with the non-singularity of $\bm U_{\bm V\mathcal L}$, $\bm J_{\bm V\mathcal L}$ (see $(\mathscr{A}_{\bm{U,J}})$), this gives $\det(\bm{K}_\infty)\neq0$. Per Section~\ref{subsec:MIMO_def}, $\bm{\mathsf{J}}'_\mathcal{LL}(s)$ therefore has a transmission zero of order $\zeta=1$ at infinity. That is, $\bm{\mathsf{J}}'_\mathcal{LL}(s)=s^{-1}\bm{K}_\infty+\mathcal{O}(s^{-2})$, so $\bm{\mathsf{J}}'_\mathcal{LL}(\infty)=\zero$ is singular.

$(\mathscr{R}_2')$ By $(\mathscr{A}_{\bm{\mathsf{E}}})$,  $\bm{\mathsf{E}}(s;\bm\gamma)$  is SPR and hence $\bm{\mathsf{J}}'_\mathcal{LL}(s)\in\mathcal{RH}_\infty$. Recall that $\bm{\mathsf{J}}_\mathcal{LL}'(s)=\bm U_{\bm V\mathcal L}\bm M_\mathcal{L}\bm{\mathsf{E}}(s;\bm\gamma)\bm M^\top_\mathcal{L}\bm J_{\bm V\mathcal L}$. Fix $s\in\overline{\C}_+$ and consider some $\bm y\in\C^{2N_\mathcal{L}}$. We show $\bm{\mathsf{J}}_\mathcal{LL}'(s)$ has full rank in $\overline{\C}_+$ by proving $\bm{\mathsf{J}}'_\mathcal{LL}(s)\bm y=\zero \Rightarrow \bm{y}=\zero$. To that end,  we let $\bm w=\bm M^\top_\mathcal{L}\bm J_{\bm V\mathcal{L}}\bm y$. Since $\bm U_{\bm V\mathcal L}$ is non-singular (by $(\mathscr{A}_{\bm{U,J}})$), $\bm M_\mathcal{L}\bm{\mathsf{E}}(s;\bm\gamma)\bm w=\zero$. As $\bm M_\mathcal{L}\bm{\mathsf{E}}(s;\bm\gamma)\bm w=\zero$, premultiplying it by $\bm y^*\bm J_{\bm V\mathcal{L}}^\top$ we have, $\bm w^*\bm{\mathsf{E}}(s;\bm\gamma)\bm w=0$ and hence, for its real part, we can write
$0=\operatorname{Re}\bigl(\bm w^*\bm{\mathsf{E}}(s;\bm\gamma)\bm w\bigr)=\bm w^*\bm{\mathsf{E}}^{\mathrm{Re}}(s)\bm w$. Since $\bm{\mathsf{E}}^{\mathrm{Re}}(s)\succ\zero$ (see $(\mathscr{A}_{\bm{\mathsf{E}}})$), it follows that $\bm w=\zero$. Then $\ker(\bm M_\mathcal{L}^\top)=\{\zero\}$ gives $\bm J_{\bm V\mathcal L}\bm y=\zero$, and the non-singularity of $\bm J_{\bm V\mathcal L}$ gives $\bm y=\zero$. Hence $\operatorname{rank}(\bm{\mathsf{J}}'_\mathcal{LL}(s))=2N_\mathcal{L}$, $\forall s\in\overline{\C}_+$.
\bibliographystyle{IEEEtran}
\bibliography{reference}

@book{Goodwin2001_Ch25,
  title     = {Control System Design},
  author    = {Goodwin, Graham Clifford and Graebe, Stefan F and Salgado, Mario E},
  year      = {2001},
  publisher = {Prentice Hall},
  address   = {Upper Saddle River, NJ},
  isbn      = {0-13-958653-9}
}

@book{passivity,
author = {Desoer, Charles A. and Vidyasagar, M.},
title = {{Feedback Systems}},
publisher = {Society for Industrial and Applied Mathematics},
year = {2009},
doi = {10.1137/1.9780898719055},
address = {},
edition   = {},
URL = {},
eprint = {}
}

@article{milano2016frequency,
  title     = {Frequency divider},
  author    = {Milano, Federico and Ortega, Alvaro},
  journal   = {IEEE Transactions on Power Systems},
  volume    = {32},
  number    = {2},
  pages     = {1493--1501},
  year      = {2017},
  publisher = {IEEE}
}

@inproceedings{aghahassani2023extended,
  author    = {Aghahassani, Mohammadamin and Castronuovo, Edgardo D. and
               Ledesma, Pablo and Milano, Federico},
  title     = {Extended Frequency Divider Formula with Inclusion of
               {DER} Control Dynamics},
  booktitle = {2023 IEEE Power \& Energy Society General Meeting (PESGM)},
  address   = {Orlando, FL, USA},
  pages     = {1--5},
  year      = {2023}
}

@book{kerci2026frequency,
  author    = {K{\"e}r{\c{c}}i, Taulant and Milano, Federico},
  title     = {Frequency Quality in Power Systems: Definition, Metrics, Control and Operation},
  publisher = {Springer Nature Switzerland},
  address={Cham},
  year      = {2026},
  isbn      = {978-3-032-04720-5}
}

@article{vaca2026impact,
  author  = {Vaca, {\'A}ngel and Milano, Federico},
  title   = {Impact of Power Fluctuations on Frequency Quality},
  journal = {IEEE Transactions on Power Systems},
  volume  = {41},
  number  = {3},
  pages   = {2347--2358},
  month   = may,
  year    = {2026}
}

@ARTICLE{DSE_task_force,
  author   = {Zhao, Junbo and Gómez-Expósito, Antonio and Netto, Marcos and Mili, Lamine and Abur, Ali and Terzija, Vladimir and Kamwa, Innocent and Pal, Bikash and Singh, Abhinav Kumar and Qi, Junjian and Huang, Zhenyu and Meliopoulos, A. P. Sakis},
  journal  = {IEEE Transactions on Power Systems},
  title    = {Power System Dynamic State Estimation: Motivations, Definitions, Methodologies, and Future Work},
  year     = {2019},
  volume   = {34},
  number   = {4},
  pages    = {3188--3198}
}

@article{lara2023powersimulationsdynamics,
  title={PowerSimulationsDynamics. jl--An Open Source Modeling Package for Modern Power Systems with Inverter-Based Resources},
  author={Lara, Jose Daniel and Henriquez-Auba, Rodrigo and Bossart, Matthew and Callaway, Duncan S and Barrows, Clayton},
  journal={arXiv preprint arXiv:2308.02921},
  year={2023}
}

@ARTICLE{power_dvider,
  author   = {Chen, Yu Christine and Dhople, Sairaj V.},
  journal  = {IEEE Transactions on Power Systems},
  title    = {Power Divider},
  year     = {2016},
  volume   = {31},
  number   = {6},
  pages    = {5135--5143}
}

@ARTICLE{Dhople-PerUnit-2023,
  author   = {Venkatramanan, D. and Dhople, Sairaj},
  journal  = {IEEE Transactions on Energy Conversion},
  title    = {Per-Unit Modeling via Similarity Transformation},
  year     = {2023},
  volume   = {38},
  number   = {2},
  pages    = {825--837}
}

@article{Mozlan,
author = {Molzahn, Daniel K. and Hiskens, Ian A.},
title = {A Survey of Relaxations and Approximations of the Power Flow Equations},
year = {2019},
issue_date = {Feb 2019},
publisher = {Now Publishers Inc.},
address = {Hanover, MA, USA},
volume = {4},
number = {1–2},
issn = {2332-6557},
url = {},
doi = {10.1561/3100000012},
journal = {Found. Trends Electr. Energy Syst.},
month = feb,
pages = {1–221},
numpages = {221}
}

@ARTICLE{Bolognani_powerflow,
  author={Bolognani, Saverio and Zampieri, Sandro},
  journal={IEEE Transactions on Power Systems}, 
  title={On the Existence and Linear Approximation of the Power Flow Solution in Power Distribution Networks}, 
  year={2016},
  volume={31},
  number={1},
  pages={163-172},
  doi={10.1109/TPWRS.2015.2395452}}

@article{Caliskan_kron,
title = {{Towards Kron reduction of generalized electrical networks}},
journal = {Automatica},
volume = {50},
number = {10},
pages = {2586-2590},
year = {2014},
issn = {0005-1098},
doi = {https://doi.org/10.1016/j.automatica.2014.08.017},
url = {},
author = {Sina Yamac Caliskan and Paulo Tabuada}
}

@article{ponce2024complex,
  title={Complex frequency divider},
  author={Ponce, Ignacio and Milano, Federico},
  journal={Electric Power Systems Research},
  volume={234},
  pages={110662},
  year={2024},
  publisher={Elsevier}
}

@ARTICLE{Lara-2024,
  author={Lara, Jose Daniel and Henriquez-Auba, Rodrigo and Ramasubramanian, Deepak and Dhople, Sairaj and Callaway, Duncan S. and Sanders, Seth},
  journal={IEEE Transactions on Power Systems}, 
  title={Revisiting Power Systems Time-Domain Simulation Methods and Models}, 
  year={2024},
  volume={39},
  number={2},
  pages={2421--2437},
  doi={10.1109/TPWRS.2023.3303291}}

\end{document}